\pdfoutput=1
\documentclass[preprint,11pt,authoryear]{elsarticle}

\journal{European Journal of Operational Research}
\usepackage{setspace}
\usepackage[left=3.8cm,right=3.8cm,top=3.7cm,bottom=3.7cm]{geometry}
\usepackage{amsmath,amssymb,amsthm}
\usepackage{graphicx,booktabs,array,multirow,multicol,arydshln}
\usepackage{float} % retained for compatibility; tables use [!h]
\usepackage[shortlabels]{enumitem}
\usepackage{subfig}
\usepackage{algorithm,algpseudocode}
\usepackage{bm,dsfont,mathrsfs}
\usepackage{tikz}
\usepackage{xcolor}
\usepackage[unicode=true,bookmarks=false,breaklinks=false,pdfborder={0 0 1},backref=false,colorlinks=true]{hyperref}
\hypersetup{breaklinks,hyperindex,citecolor=blue,linkcolor=blue,urlcolor=blue}
\usepackage{microtype}
\allowdisplaybreaks[4]
\graphicspath{{images/}}

\newtheorem{theorem}{Theorem}
\newtheorem{lemma}{Lemma}

\newtheorem{definition}{Definition}

\newcommand{\red}[1]{\textcolor{black}{#1}}

\begin{document}
\begin{frontmatter}

\title{Enhancing Functional Data Rankings with Shape-Adaptive Band Depths}

% Author order and work-performing affiliations follow the supplied manuscript.
\author[nus]{Peiyao Liu}
\author[iowa]{Xudong Zhang}
\author[iowa]{Yong Chen\corref{cor1}}
\cortext[cor1]{Corresponding author. \textit{Email address}: yong-chen@uiowa.edu (Yong Chen)}

\affiliation[nus]{organization={Department of Industrial Systems Engineering and Management, National University of Singapore},
    addressline={1 Engineering Drive 2}, city={Singapore}, postcode={117576}, country={Singapore}}
\affiliation[iowa]{organization={Department of Industrial and Systems Engineering, The University of Iowa},
    addressline={4135 Seamans Center}, city={Iowa City}, state={IA}, postcode={52242-1527}, country={USA}}

\begin{abstract}
Depth-based ranking provides a principled and nonparametric way to order functional data, supporting tasks such as anomaly detection, prioritization, and resource allocation in decision-making contexts. However, most classical functional depths primarily emphasize magnitude shifts and under-represent shape variations, while others capture selected shape features at the expense of magnitude sensitivity. To address this, we introduce a seminorm-based functional shape distance ($FSD$), a translation-invariant pseudometric for quantifying shape differences between functional curves. Leveraging $FSD$ to weight band-inclusion events, we develop the shape-adaptive band depth (SABD) and its modified version (MSABD), which assign greater influence to bands that are more similar in shape to the target curve. This construction preserves the magnitude sensitivity of band depths while substantially improving the ranking of curves that differ in shape; it also reduces to standard band depths when shape similarity is ignored. We establish restricted affine invariance, monotonicity along vertical shifts, vanishing depth under diverging shape discrepancies, and fixed-grid consistency under suitable conditions. Simulations and two real-data studies show improved discrimination in many shape-outlier settings and competitive performance in robust mean estimation. These findings illustrate the potential of depth-based rankings to support sample prioritization in quality control and the identification of atypical environmental profiles.
\end{abstract}

%% Research highlights (included in main.tex, following the original Control EJOR template).
\begin{highlights}
\item Introduce functional shape distance to compare curves by shape.
\item Develop shape-adaptive band depths for ranking functional data.
\item Establish invariance, monotonicity, and consistency properties.
\item Improve outlier detection and robust mean estimation in evaluations.
\item Demonstrate ranking-based inspection and monitoring decisions.
\end{highlights}

% The first term is from the EJOR Keywords controlled list (see EURO 2025 report).

\end{frontmatter}

\section{Introduction}
% shape analysis
% functional data(data analytics in business decision making， ranking 的意义：anomaly detection(risk management)， visualization， ), model-based, nonparametric data-driven. credit score;分级
With the increasing availability of data recorded as curves or trajectories, the field of functional data analysis (FDA) has rapidly developed. Unlike finite-dimensional multivariate data, functional data are inherently infinite-dimensional and often observed on dense or irregular grids of a continuum, such as time or space \citep{fda}. Typical examples include protein levels \citep{chen2019functional}, demand trajectories \citep{rennie2021outlier}, sale curves \citep{lei2023new}, and consumer engagement trajectories \citep{zhang2020frontiers}.  Model-based FDA extends classical statistical tools such as principal components, analysis of variance, and regression to the functional setting by treating data as realizations of random functions. On the other hand, nonparametric inference often relies on notions of ordering, quantiles, or ranking, providing a model-free way to capture centrality and variability.

Among various statistical concepts, this paper focuses on ranking, which plays a fundamental role in a wide range of applications in management science, including recommender systems \citep{adomavicius2016classification}, credit risk evaluation \citep{hilscher2017credit}, and ranking and selection under uncertainty \citep{rojasgonzalez2025biobjective}. In all these settings, ranking informs decision making by guiding prioritization and resource allocation through ordered evaluations of alternatives. In particular, ranking algorithms identify the most relevant products for users in recommender systems, differentiate borrowers by their likelihood of default in credit risk analysis, and identify promising alternatives when their performance is uncertain. Through these mechanisms, ranking translates complex data structures into actionable insights that enhance managerial efficiency and decision quality. %tonnage profiles \citep{jeong2018statistical} A natural framework for formalizing such rankings is provided by the concept of statistical depth.

Originally developed for multivariate data, statistical depth provides a center–outward ordering of observations within a population or sample. Each observation is assigned a nonnegative value that reflects its centrality with respect to a probability distribution. High depth values indicate central points, whereas low values suggest potential outliers. The observation with the maximum depth—the ``deepest observation''—is regarded as the center, serving as a multivariate analogue of the median. Due to this feature, multivariate depth has become an appealing and powerful tool for handling different statistical problems, including visualization and decision making \citep{dai2018functional,qu2022sparse}, outlier detection \citep{cheng2000monitoring,chen2008outlier}, classification \citep{ghosh2005data,li2012dd}, parameter inference \citep{liu2022nonparametric}, and prediction \citep{taylor2026depth}. For a comprehensive survey of multivariate depths, see \cite{liu1999multivariate} or \cite{zuo2000general}.

Extending multivariate depth notions to functional data is not straightforward. First, many classical definitions suffer from degeneracy in infinite-dimensional function spaces. That is, with probability one, all the functions will have zero depth \citep{chakraborty2014data,chakraborty_spatial_2014}. This occurs because the functional space is too rich: the set of projections is infinite, and extreme projections drive depth values to zero. Second, meaningful rankings must account for both magnitude and shape characteristics of the curves. Magnitude shifts correspond to overall vertical deviations, while shape variations reflect distinct patterns or structural deviations. Failure to capture either aspect may lead to misleading rankings and weaken the ability of depth to distinguish between magnitude outliers and shape outliers. Third, \red{computing certain multivariate depths can become prohibitively expensive as data dimensionality increases} \citep{liu2014computing}, rendering direct extensions to densely sampled functional data computationally prohibitive. These challenges motivate the development of functional depths, i.e., depth notions specifically tailored for functional data. Since the pioneering work of \cite{fraiman2001trimmed}, a great deal of attention has been devoted to the study of functional depths. Broadly, existing approaches can be grouped into three families: integrated depths, distance-based depths, and geometric depths.

Integrated depths are defined by computing the depth of $x(t)$ at each $t \in I$ with respect to the corresponding marginal distribution, and then averaging these values by integrating over the domain \citep{fraiman2001trimmed}. They are closely related to multivariate depths, essentially extending one-dimensional notions by integration. Examples include integrated halfspace depth \citep{claeskens2014multivariate}\red{. Related functional depth constructions include extremal depth} \citep{narisetty2016extremal}, \red{functional spatial depth} \citep{chakraborty2014data,chakraborty_spatial_2014}, and its kernel-based version \citep{sguera2014spatial}. More recently, \cite{yeon2025regularized} proposed a regularized halfspace depth to address degeneracy, and \cite{elias2023integrated} introduced an integrated depth specifically designed for partially observed functional data. \red{In particular, methods based primarily on pointwise depth evaluations may underweight global shape variations, making certain shape outliers harder to distinguish.}

Distance-based depths define centrality in terms of pairwise distances between curves. This family includes $L^\infty$ depth \citep{long2015study} and $h$-mode depth \citep{wynne2025statistical}, which measure distances through functional norms and are sensitive to magnitude shifts. Other variants, such as the functional tangential angle pseudo-depth and its robust version \citep{kuhnt2016angle}, use derivatives to measure angular differences and are designed to capture shape characteristics, but they break down in the presence of magnitude shifts. Elastic depths \citep{harris2021elastic} also target shape characteristics through elastic distances, but yield separate amplitude and phase depths rather than a single ranking. Distance-based depths are flexible, allowing the use of various distance measures tailored to specific applications, but their performance heavily depends on the chosen metric, and they generally lack key depth properties such as monotonicity or maximization at the center.

Geometric depths, in contrast, do not rely on integration or distance but instead build on the graphical representation in the parallel coordinate. Typical examples include the band depth \citep{lopez2009concept}, half-region depth \citep{lopez2011half}, and simplicial band depth \citep{lopez2014simplicial}. These methods provide intuitive interpretations; for instance, band depth produces rankings based on curve inclusion, evaluating how often a curve lies within the bands formed by other sample trajectories. However, they remain limited in capturing shape variations, as inclusion-based rules cannot distinguish between curves that lie within the same band, even when their shapes differ substantially. The total variation depth \citep{huang2019decomposition} separates shape and magnitude components, but does not combine them into a single ranking.

To sum up, most existing functional depths struggle to produce reliable rankings when both magnitude shifts and shape variations are present. Motivated by this limitation, we develop a depth-based ranking framework for functional data that effectively addresses both aspects. We first introduce the functional shape distance ($FSD$), \red{a seminorm-based measure of shape discrepancy} that satisfies identity, symmetry, subadditivity, homogeneity, scaling monotonicity, and translation invariance. Two practical and complementary constructions are provided: (i) vertical-alignment $p$-norms capturing smooth shape differences, and (ii) first-order differencing capturing rough structural deviations. Building on $FSD$, we propose the shape-adaptive band depth ($SABD$) and its modified version ($MSABD$), which weight bands via an $FSD$-based shape-adaptive kernel. This design preserves the desirable magnitude sensitivity of band depths ($BD$s) while substantially improving the ranking of curves that differ in shape, and it recovers classical $BD$s as special cases when the kernel is constant. We establish key theoretical guarantees, including restricted affine invariance, monotonicity, vanishing-at-infinity, and consistency. Extensive simulations and two real-data studies \red{demonstrate improved or competitive ranking performance in functional outlier detection and robust mean estimation.}

The remainder of this paper is organized as follows. Section~\ref{sec:method} develops the proposed $SABD$ and $MSABD$ based on $FSD$. Section~\ref{sec:property} establishes their theoretical properties. Section~\ref{sec:numerical} conducts numerical studies on functional outlier detection, robust mean estimation, and component ablation. Section~\ref{sec:case} presents two real-data case studies. Finally, Section~\ref{sec:conclusion} concludes the paper and discusses potential extensions.

\section{Methodology}
\label{sec:method}
In this section, we first review $BD$s and related preliminaries in Section~\ref{subsec:pre}. Then the concept of $FSD$ is introduced in Section~\ref{subsec:ShapeDist}. Finally, $SABD$s incorporating $FSD$ are proposed in Section~\ref{subsec:WMBD&WBD} to provide depth-based rankings of functional data in the presence of both magnitude shifts and shape variations.

\subsection{Preliminaries on Band Depths}\label{subsec:pre}
$BD$ is a widely used functional depth measure, built upon the concept of a functional band. Intuitively, a functional band represents the region bounded by $j$ functional curves in a parallel coordinate system. The formal definition is given as follows:

\begin{definition}[Functional Band]
\label{band_definition}
Let $x_{i_1}(t), x_{i_2}(t), \ldots, x_{i_j}(t)$ be $j$ functional curves defined over $t \in I$. The functional band $B(x_{i_1}, x_{i_2}, \ldots, x_{i_j})$ delimited by these $j$ curves is defined as:
\begin{equation}
B(x_{i_1}, x_{i_2}, \ldots, x_{i_j}) = \left\{ (t, x(t)) : t \in I, \ \min_{r=i_1,\ldots,i_j} x_{r}(t) \leq x(t) \leq \max_{r=i_1,\ldots,i_j} x_{r}(t) \right\}.
\end{equation}
\end{definition}

\begin{figure}[!htbp]
	\centering 
	\includegraphics[scale=0.6]{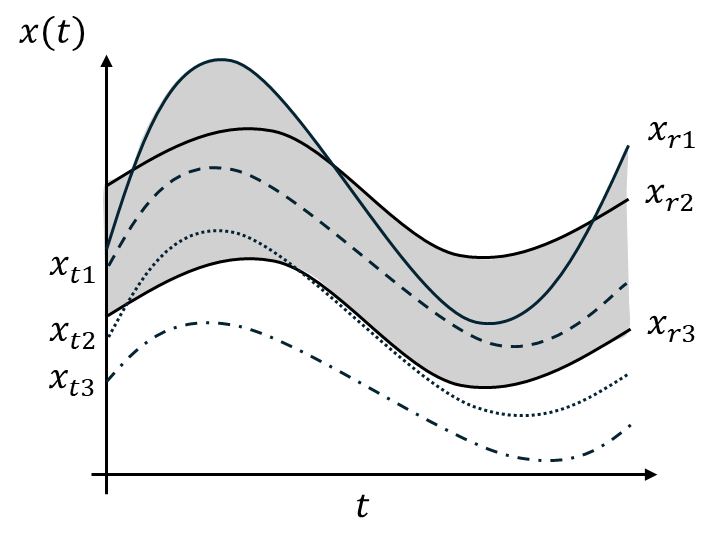} 
	\caption{{Illustration of functional band.}}
	\label{illustration_band}
\end{figure}

This construct provides a natural way to quantify the centrality of a target curve with respect to reference curves. For example, the band $ B(x_{r1},x_{r2},x_{r3}) $ is illustrated as the shaded area in Figure \ref{illustration_band}, where the dashed line curve $ x_{t1} $ is \emph{completely} inside the band (denoted as $ x_{t1} \subseteq B(x_{r1},x_{r2},x_{r3}) $), the dotted line curve $ x_{t2} $ is \emph{partially} inside the band, and the dash-dot line curve $ x_{t3} $ is \emph{outside} the band. 
Compared with other two curves $ x_{t2}$ and $x_{t3} $, $ x_{t1} $ is considered to be more ``centrally-located'' and resembles more to the shape of $ x_{ri},i =1,2,3 $. Consequently, counting band inclusion events yields a natural ranking by depth from central to extreme.

Based on this notion, the band depth $BD(x; \mathcal{X})$ is defined as the probability that $x$ lies \emph{completely} inside a band formed by a given set of curves randomly sampled from the stochastic process $\mathcal{X}$. In practice, $\mathcal{X}$ is replaced by a finite sample drawn from it, i.e., $X_n = \{x_{1}, x_{2}, \ldots, x_{n}\}$. The $BD$ of a curve $x$ with respect to the functional sample $X_n$ is defined as follows:       
 \begin{definition}[Band Depth]
 	\label{band_depth_definition}
Given a functional curve $x$ and sample $X_n = \{x_{1}, x_{2}, \ldots, x_{n}\}$ defined over the continuum $I$, the band depth $BD(x; X_n)$ is
\begin{equation}
BD(x; X_n) = \sum_{j=2}^{J} {n \choose j}^{-1} \sum_{1\leq i_1<i_2<\cdots<i_j\leq n} \mathbf{1} \left\lbrace x \subseteq B(x_{i_1},x_{i_2},...,x_{i_j}) \right\rbrace, \red{2\leq J\leq n},
\end{equation}
where $J$ denotes the maximum band size considered. 
 \end{definition}

 Adopting the Lebesgue measure on $I$, $BD$ has been extended to a modified version, termed the modified band depth ($MBD$) \citep{lopez2009concept}. Unlike $BD$, which only counts cases where the target curve lies \emph{completely} inside the band, $MBD$ also accounts for cases where the curve is \emph{partially} inside. Formally, define the subset of $I$ where $x$ lies within the band delimited by $j$ curves as
 \begin{equation*}
 A_j\Big(x\subseteq B(x_{i_1},x_{i_2},...,x_{i_j})\Big)=\{ t\in I:\min_{r=i_1,i_2,...,i_j}x_r(t) \leq x(t) \leq  \max_{r=i_1,i_2,...,i_j}x_r(t) \}.
 \end{equation*}

The modified band depth is then defined as follows:
\begin{definition}[Modified Band Depth]
\label{modified_band_depth_definition}
Given a functional curve $x$ and sample $X_n = \{x_{1}, x_{2}, \ldots, x_{n}\}$ defined over the continuum $I$, the modified band depth $MBD(x;X_n)$ is
\begin{equation}
MBD(x; X_n) = \sum_{j=2}^{J} {n \choose j}^{-1} \sum_{1\leq i_1<i_2<\cdots<i_j\leq n}\lambda_{r}\Big(A_j(x \subseteq B(x_{i_1},x_{i_2},...,x_{i_j}))\Big),\red{2\leq J\leq n},
\end{equation}
where $\lambda$ denotes the Lebesgue measure on $I$, and $\lambda_r(A_j(\cdot)) = \frac{\lambda(A_j(\cdot))}{\lambda(I)}$ is the normalized Lebesgue measure.
\end{definition}

While the numerical values of $BD(x;X_n)$ and $MBD(x; X_n)$ may vary with $J$, the relative ordering of curves is generally stable and only marginally affected \citep{lopez2009concept}. Following \citet{lopez2009concept}, we use $J=3$ for $BD$ and $J=2$ for $MBD$ throughout this paper.
 
\begin{figure}[h]
  \centering
  \subfloat[$BD$ is able to distinguish two curves.]
    {\includegraphics[scale=0.57]{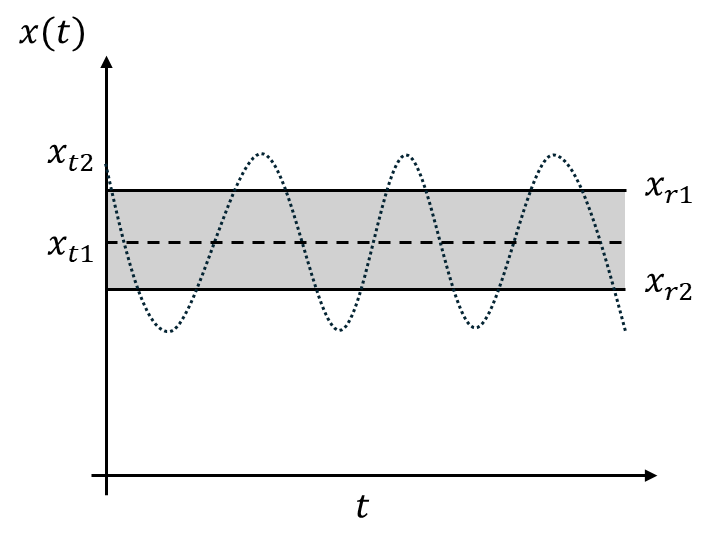}\label{BD_sensitivity_a}}
  \subfloat[$BD$ is not able to distinguish two curves.]
    {\includegraphics[scale=0.57]{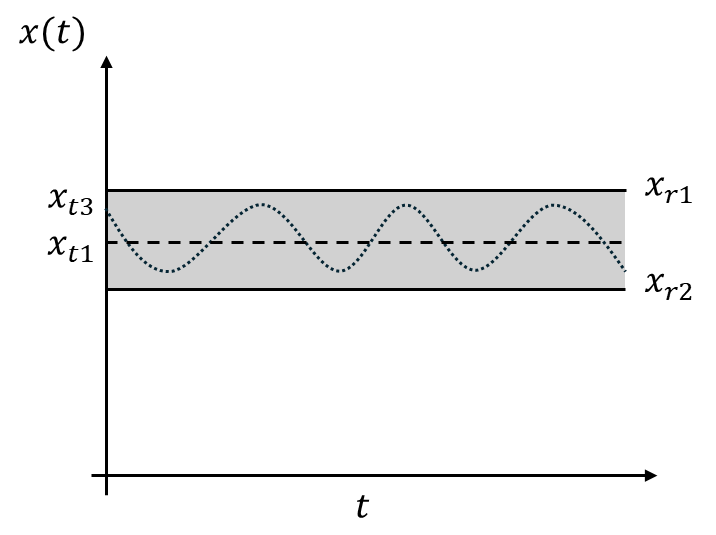}\label{BD_sensitivity_b}}
	\caption{{Limited sensitivity of band depths to shape outlyingness.}}
	\label{BD_sensitivity}
\end{figure}

Compared with other functional depths, band depths are effective in capturing shape variations, as the functional band is sensitive to deviations in curve shape. As shown in Figure \ref{BD_sensitivity_a}, the band contributes to the depth of $x_{t1}$ but not to $x_{t2}$, since $x_{t2}$ is outside the band.
However, this sensitivity is limited. As shown in Figure \ref{BD_sensitivity_b}, although $x_{t3}$ displays clear shape variations, it contributes equally to the depth as the linear curve $x_{t1}$, because both are fully enclosed by the band. Consequently, band depths are ineffective in distinguishing curves with irregular shapes when they remain entirely within the band, leading to mis-ordering.

Motivated by this, we propose new functional depths by leveraging functional shape distance. Our goal is to improve depth-induced rankings of functional data by enhancing their sensitivity to diverse shape characteristics while maintaining the ability of band depths to capture magnitude patterns.

\subsection{Functional Shape Distance} \label{subsec:ShapeDist}
In this section, we introduce \red{a seminorm-based construction of} $FSD$, which quantifies the dissimilarity between a pair of functional curves in terms of their shapes.

\begin{definition}[Functional Shape Distance]
\label{shape_distance_definition}
Let $x_i\in\mathcal{H}, i=1,2,3$, where $\mathcal{H}$ is a Hilbert space of real-valued functions defined over the continuum $I$.
$FSD$ is a pseudometric that measures shape dissimilarity between two functional curves, $\mathcal{H}\times\mathcal{H}\rightarrow[0,\infty)$, and satisfies the following properties:

(P1) Shape identity: $FSD(x_1,x_1)=0$.

(P2) Symmetry: $FSD(x_1,x_2)=FSD(x_2,x_1)$.

(P3) Subadditivity: $FSD(x_1,x_2)\leq FSD(x_1,x_3)+FSD(x_2,x_3)$.

(P4) Homogeneity: $FSD(ax_1,ax_2)=|a|FSD(x_1,x_2),  a\in \mathbb{R}$.

(P5) Scaling monotonicity: $FSD(x_1,x_2) \geq FSD(a(x_1-x_2)+x_2,x_2),\ 0<a<1$, with strict inequality when $FSD(x_1,x_2)>0$.

(P6) Translation invariance: $FSD(x_1,x_2)=FSD(x_1+k_1+x_3,x_2+k_2+x_3),  k_1,k_2\in \mathbb{R}$.
\end{definition}

\begin{figure}[!t]
  \centering
  \subfloat[Scaling monotonicity (P5).]
    {\includegraphics[scale=0.51]{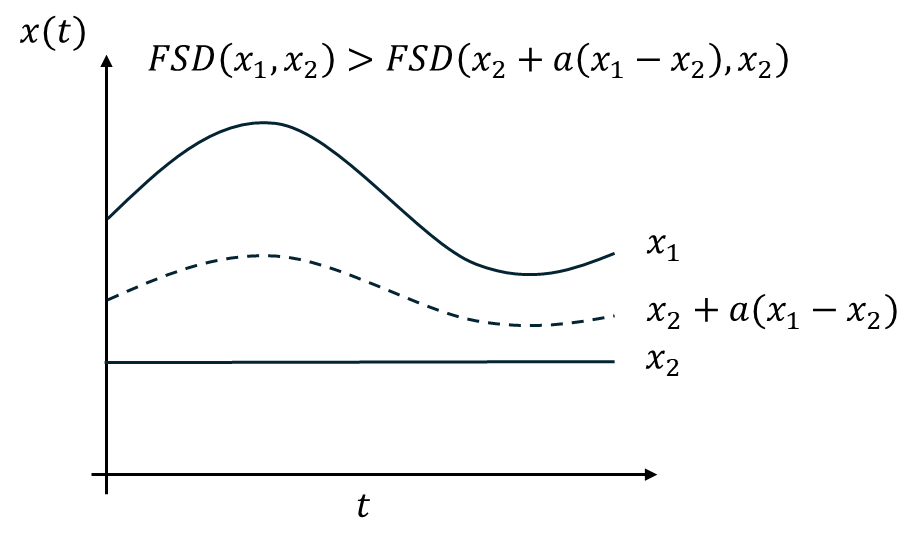}\label{fig:P5}}
  \subfloat[Translation invariance (P6).]
    {\includegraphics[scale=0.51]{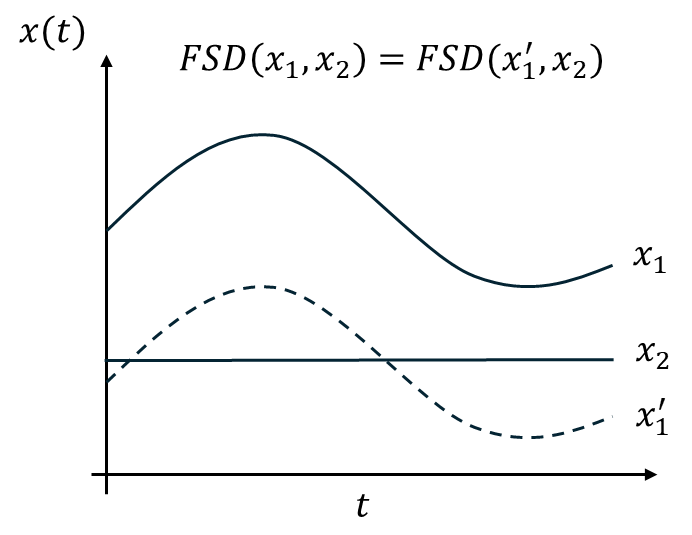}\label{fig:P6}}
	\caption{{Illustration of $FSD$ properties.}}
	\label{fig:P}
\end{figure}

The first three properties (P1)–(P3) follow directly from the axioms of a pseudometric.
Property (P4) states that $FSD(x_{1},x_{2})$ changes by a factor of $|a|$ if both curves are scaled by $a$.
Property (P5), illustrated in Figure \ref{fig:P5}, indicates that $FSD(a(x_1-x_2)+x_2,x_2)$ decreases monotonically as $a \rightarrow 0$, and strictly so whenever $FSD(x_1,x_2)>0$. When $a=0$, $a(x_1-x_2)+x_2$ coincides with $x_2$. 
Property (P6) ensures that $FSD(x_1,x_2)$ remains unchanged as long as the relative shape difference between $x_1$ and $x_2$ is preserved, as shown in Figure \ref{fig:P6}. In particular, when $x_3=x_2-x_1$ and $k_{1}=k_{2}=0$ in (P6), we obtain the following lemma:
\begin{lemma}[Symmetric Flipping Invariance]
\label{SD symmetric flipping property}
$FSD$ is invariant under the symmetric flipping of one curve w.r.t the other, i.e.,
\begin{equation*}
FSD(x_1,x_2)=FSD(2x_2-x_1,x_2).
\end{equation*}
\end{lemma}

Such an $FSD$ that satisfies Properties (P1)–(P6) can be constructed from a shape-preserving seminorm. A seminorm is a nonnegative function over a vector space that satisfies nonnegativity, homogeneity, and subadditivity. We define a seminorm $\|\cdot\|_s$ as \emph{shape-preserving} if it is invariant under vertical shifts, i.e., $\|x_1\|_s=\|x_1+k\|_s, k\in\mathbb{R}$. Theorem~\ref{theo: FSD} establishes that an $FSD$ can be constructed based on a shape-preserving seminorm, with detailed proof provided in Appendix~A.
\begin{theorem}[$FSD$ Induced by a Shape‐Preserving Seminorm]
\label{theo: FSD}
    Let $\|\cdot\|_s$ be a shape-preserving seminorm, then 
    \begin{equation*}
        FSD(x_1,x_2) = \|x_1 - x_2\|_{s}
    \end{equation*}
    defines a functional shape distance that satisfies Properties (P1)–(P6) in Definition \ref{shape_distance_definition}.
\end{theorem}

Definition~\ref{shape distance induced by p norm} further implements this idea by deriving one class of shape-preserving seminorm from the standard $p$-norm through optimal vertical alignment, and thereby defines the induced distance $FSD_p$. 

\begin{definition}[$FSD$ induced by the $p$-norm]
\label{shape distance induced by p norm}
Let $x_1$ and $x_2$ be functional curves defined on a continuum $t\in I$. 
For implementation, we evaluate them on a discrete grid $\{t_l\}_{l=1}^T$ and regard the sampled values as vectors in $\mathbb{R}^T$. 
Then an $FSD$ can be constructed through the minimization of the $p$-norm \red{for $1\leq p<\infty$}, which induces a shape-preserving seminorm:
\begin{equation}
\label{eq:FSD1}
FSD_p(x_1,x_2)=\min_{k\in \mathbb{R}}\|x_1-x_2+k\|_p=\min_{k\in \mathbb{R}}\left(\sum_{l=1}^{T}\lvert x_1(t_l)-x_2(t_l)+k\rvert^p\right)^{1/p}.
\end{equation}
\end{definition}

Special cases of $FSD_p$ include:
\begin{enumerate}
\item \textbf{$L^1$-based $FSD$:}
\begin{equation*}
FSD_1(x_1,x_2)= \min_{k \in \mathbb{R}} \sum_{l=1}^{T} \lvert x_1(t_l)-x_2(t_l)+k\rvert.
\end{equation*}

\item \textbf{$L^2$-based $FSD$:}
\begin{equation*}
FSD_2(x_1,x_2)= \min_{k \in \mathbb{R}} \left(\sum_{l=1}^{T} \lvert x_1(t_l)-x_2(t_l)+k\rvert^2 \right)^{1/2}.
\end{equation*}

\item \textbf{$L^\infty$-based $FSD$:}
\begin{equation*}
FSD_\infty(x_1,x_2)=\min_{k \in \mathbb{R}} \max_{1\le l \le T} \lvert x_1(t_l)-x_2(t_l)+k\rvert.
\end{equation*}
\end{enumerate}

Intuitively, $FSD_1$ minimizes the \red{total} absolute deviation between two curves, $FSD_2$ minimizes the \red{sum of squared deviations}, and $FSD_\infty$ minimizes the maximum deviation after vertical alignment. Denote $d=x_1-x_2$, the alignment constant admits closed-form solutions under common $p$-norms: 
$k^\star_{1}=-\operatorname{median}(d(t_1),\ldots,d(t_T))$, $k^\star_{2}=-\bar d$, $k^\star_{\infty}=-\tfrac{1}{2}(\max_l d(t_l)+\min_l d(t_l))$, whose derivations are provided in Appendix C.

Besides the $p$-norm-based construction, another class of shape-preserving seminorms can be defined using discrete differencing operators, as given in Definition~\ref{shape distance induced by differencing}. Compared with the $p$-norm formulation, incorporating first-order differencing enhances sensitivity to rough structural deviations between curves—such as high-frequency noise, oscillations, or abrupt changes in slope. Consequently, $FSD'$ provides finer discrimination of rough structural deviations, whereas $FSD_p$ offers greater sensitivity to smooth shape differences.

\begin{definition}[$FSD$ induced by differencing]
\label{shape distance induced by differencing}
Let $\Delta x(t_l)=x(t_{l+1})-x(t_l)$, $l=1,\ldots,T-1$, denote the first-order differencing operator on a grid with $T\geq2$.
An $FSD$ can be defined based on a norm of the differenced curves;
here we illustrate the idea via the $L^\infty$ norm:
\begin{equation}
\label{eq:FSD2}
FSD'(x_1,x_2) = \max_{1\le l < T} \lvert \Delta x_1(t_l)-\Delta x_2(t_l)\rvert.
\end{equation}
\end{definition}
The map $x\mapsto\|\Delta x\|_\infty$ is a shape-preserving seminorm because differencing is linear and annihilates constant shifts. Thus $FSD'$ satisfies Properties (P1)--(P6) by Theorem~\ref{theo: FSD}, and the subsequent depth properties also apply to the differencing-based variants under their stated assumptions.

\subsection{Shape-Adaptive Band Depths} \label{subsec:WMBD&WBD} 
As discussed in Section \ref{subsec:pre}, classical $BD$ is limited in capturing shape patterns, as it treats all bands equally regardless of their similarity to the target curve. To overcome this limitation, we introduce the $SABD$, which assigns different weights to bands according to their shape similarity with the target curve. This is achieved through a kernel function that transforms the $FSD$, introduced in Section \ref{subsec:ShapeDist}, into a similarity weight \citep{blanquero2019functional}.

To this end, we first define the maximum shape distance ($MSD$) between a target curve $x$ and a band  $B(x_{i_1},x_{i_2})$:
\begin{equation*}
    MSD(x;x_{i_1},x_{i_2})=\frac{\max\{FSD(x,x_{i_1}),FSD(x,x_{i_2})\}}{\sigma},
\end{equation*}
where $\max\{FSD(x,x_{i_1}),FSD(x,x_{i_2})\}$ captures the maximum shape dissimilarity between $x$ and the two band boundaries. The denominator $\sigma$ is a scale statistic of the pairwise shape distances that is homogeneous under nonzero rescaling, i.e., $\sigma(|a|\cdot FSD)=|a|\cdot\sigma(FSD)$. It is typically chosen as the median of the pairwise $FSD$ values within $X_n$: $\sigma=\operatorname{median}\{FSD(x_{i_1},x_{i_2}):1\leq i_1<i_2\leq n\}$. When this median is zero but some pairwise distance is positive, we instead use the largest pairwise distance; if all pairwise distances are zero, we set the kernel weight to $1$ when both target-to-boundary distances vanish and to $0$ otherwise (equivalently, $MSD=0$ or $+\infty$, respectively, with $\kappa(+\infty)=0$). This convention avoids division by zero and preserves scale invariance. The population results below use a fixed positive population scale, typically the population median of pairwise $FSD$ values.

Based on this, Definition~\ref{def:SAK} introduces the shape-adaptive kernel $\kappa(x;x_{i_1},x_{i_2})=\kappa(MSD(x;x_{i_1},x_{i_2}))$, whose values are non-increasing in $MSD$; it equals 1 when $MSD=0$ and approaches 0 as $MSD\rightarrow\infty$.

\begin{definition}[Shape-Adaptive Kernel]\label{def:SAK}
Given a functional curve $x$ and a band $B(x_{i_1},x_{i_2})$ formed by two sample curves in $X_n$, we consider two forms of the shape-adaptive kernel. The first is a Gaussian-type kernel:
\begin{equation}
\label{eq:kernel1}
\kappa_1(x;x_{i_1},x_{i_2}) =
\exp\left(-\tfrac{1}{2} MSD(x;x_{i_1},x_{i_2})^{2}\right).
\end{equation}
The second is a reciprocal-type kernel:
\begin{equation}
\label{eq:kernel2}
\kappa_2(x;x_{i_1},x_{i_2}) = \frac{1}{1+MSD(x;x_{i_1},x_{i_2})}.
\end{equation}
\end{definition}

In particular, the Gaussian kernel $\kappa_1$ decays rapidly, emphasizing bands with strong similarity and sharply reducing the effect of dissimilar ones. In contrast, the reciprocal kernel $\kappa_2$ decreases more slowly, providing heavier tails and thus allowing moderately dissimilar bands to retain noticeable influence. The $SABD$ is then defined as follows.

\begin{definition}[Shape-Adaptive Band Depth]\label{def:SABD}
Given a functional curve $x$ and sample $X_n=\{x_1,x_2,\ldots,x_n\}$ defined over the continuum $I$, the shape-adaptive band depth $SABD(x;X_n)$ is
\begin{equation}
\label{eq:SABD}
    SABD(x;X_n) = {n \choose 2}^{-1} \sum_{1\le i_1<i_2\le n} 
\kappa(x; x_{i_1},x_{i_2})
\mathbf{1}\{x \subseteq B(x_{i_1},x_{i_2})\}.
\end{equation}
\end{definition}

The modified version $MSABD$ is defined similarly as follows.
\begin{definition}[Modified Shape-Adaptive Band Depth]
	\label{weighted_modified_band_depth}
Given a functional curve $x$ and sample $X_n = \{x_{1},x_{2},...,x_{n}\}$ defined over the continuum $I$, the modified shape-adaptive band depth $MSABD(x;X_n)$ is
	\begin{equation}
    \label{eq:MSABD}
	MSABD(x;X_n)=  {n \choose 2}^{-1} \sum _{1\leq i_{1} 
		< i_{2} \leq n} \kappa(x; x_{i_1},x_{i_2})
	\lambda_{r}\Big(A_2(x\subseteq B(x_{i_1},x_{i_2})) \Big),
	\end{equation}
	where $ \lambda_{r},A_{j}$ are defined in Definition \ref{modified_band_depth_definition} with $J=2$.
\end{definition}

Although we define the methods with 
$J=2$, the extension to $J>2$ is straightforward, and the additional benefit is not significant. Choosing between $SABD$ and $MSABD$ depends on the characteristics of the functions under study and the analytical objective. In general, $SABD$ is well suited for producing fine-grained rankings when shape sensitivity is paramount, as the full-band constraint amplifies sustained deviations. However, this strict requirement also raises the risk of depth ties, since many curves may not lie entirely within the bands and thus receive similar depth values. $MSABD$ mitigates ties by permitting partial band inclusion and improves robustness to intermittent or uneven departures. It yields more stable rankings and achieves a better balance between magnitude and shape information. \red{Because $SABD$ retains the full-band inclusion condition, it does not eliminate the zero-depth degeneracy of classical $BD$ in population or leave-one-out evaluations; $MSABD$ alleviates this limitation through partial band inclusion.}

\subsection{Computational Considerations and Algorithm}\label{subsec:comp}

In this section, we provide the computation procedure for the proposed shape-adaptive depths and the induced ranking in Algorithm~\ref{alg:sabd}.

\begin{algorithm}[!h]
\textbf{Input:} functional sample $X_n=\{x_1,\ldots,x_n\}$, seminorm $\|\cdot\|_s$, kernel $\kappa$.\\
\textbf{Output:} $\{\text{Depth}(x_i)\}_{i=1}^n$ and the induced ranking.\\
1. Precompute pairwise distances $FSD(x_i,x_j)$ according to Equation~(\ref{eq:FSD1}) or (\ref{eq:FSD2}).\\
2. Set $\sigma$ to the pairwise $FSD$ median, with the zero-median convention above.\\
3. For each target curve $x_i$:\\
\hspace*{0.5cm}3.1 Enumerate all pairs $B(x_j,x_k)$, $1\leq j<k\leq n$, as in Definitions~\ref{def:SABD}--\ref{weighted_modified_band_depth}.\\
\hspace*{0.5cm}3.2 For each band, evaluate $MSD$ and the kernel weight by Equation~(\ref{eq:kernel1}) or (\ref{eq:kernel2}).\\
\hspace*{0.5cm}3.3 For $SABD$, accumulate the full-band contributions by Equation~(\ref{eq:SABD}); for $MSABD$, accumulate the weighted inclusion proportions by Equation~(\ref{eq:MSABD}).\\
4. Return $\{\text{Depth}(x_i)\}_{i=1}^n$ and order the curves by depth.
\caption{Computation of shape-adaptive depths ($SABD/MSABD$, $J=2$).}
\label{alg:sabd}
\end{algorithm}

The direct procedure evaluates $O(n^2)$ bands per target, with $O(T)$ operations per band, leading to $O(n^3T)$ time for all $n$ curves. For $MSABD$, an equivalent exact computation avoids enumerating these bands: for each target, sort the reference curves by their $FSD$ values and process them in ascending order. Because the kernel weight depends on the maximum distance to the two band boundaries, every band formed with a previously processed curve has a weight determined by the current curve. At each grid point, counts of previously processed curves above and below the target give the number of bands containing it, allowing their weighted contributions to be accumulated directly. Pairwise $FSD$ computation requires $O(n^2T)$ time; sorting and updating these counts take $O(n\log n)$ and $O(nT)$ time per target, respectively. Thus, all $MSABD$ values can be computed exactly in $O(n^2(T+\log n))$ time, while the general complexity of $SABD$ remains $O(n^3T)$.

Pruning can further reduce the computational burden. Relative to a target, any band whose two boundaries lie entirely above or entirely below the target contributes zero and can be discarded without changing the depth. This exact pruning reduces the number of bands evaluated in practice, although it does not improve the worst-case bound. Alternatively, retaining only the $\omega_n\ll n$ reference curves with the smallest $FSD$ values reduces the candidate bands per target from $O(n^2)$ to $O(\omega_n^2)$, yielding additional savings at the cost of an approximate depth that may change the ranking.

Finally, when the ranking is used for outlier detection, it is often desirable to complement it with a binary decision rule by introducing a threshold $\tau$: any curve with $\text{Depth}(x_i)<\tau$ is flagged as a potential outlier, while those above the threshold are treated as normal. In the absence of labels, $\tau$ can be determined in a fully unsupervised manner by a bootstrap-based procedure. Specifically, one can generate bootstrap replicates that mimic the depth distribution without outliers by either (i) resampling curves with probabilities proportional to their depth or (ii) discarding the shallowest curves before resampling \citep{chen2008outlier}. The empirical quantiles of this distribution then yield adaptive thresholds; \red{for example, a lower empirical quantile may be used as a data-driven cutoff for screening curves with unusually small depths}. In this way, bootstrap calibration translates continuous depth measures into interpretable and actionable rules for outlier detection.

\section{Theoretical Properties}
\label{sec:property}
% JOC: computational complexity(交叉和上下), sample version vs population version, finite version vs infinite version
% BD存在depth ties
In this section, we establish four fundamental properties of the proposed $SABD$ and $MSABD$. Specifically, we consider (i) restricted affine invariance, (ii) monotonicity, (iii) vanishing at infinity, and (iv) consistency. Under the assumptions specified below, these properties establish transformation invariance, maximality along centered shift families, decay for increasingly shape-distant curves, and large-sample consistency. Collectively, they serve as guarantees that the proposed depths yield a stable and interpretable basis for ranking curves across the entire spectrum, from central to extreme. Detailed proofs of all results are provided in Appendix~B.

It is worth noting that, unlike in the multivariate setting, full affine invariance is not a natural requirement for functional data \citep{lopez2009concept}. We therefore focus on a restricted form that is meaningful in the functional image space: the depth measure should remain unchanged under uniform scaling and shifting of functional values while the domain $I$ is fixed. Theorem \ref{thm:restricted_affine_invariance} formalizes this property and guarantees that the depth-based ordering of curves is unaffected by scale or baseline shifts, which are extrinsic to shape.

\begin{theorem}[Restricted Affine Invariance]
\label{thm:restricted_affine_invariance}
Provided a stochastic process $\mathcal X$ and a curve $x$ observed on a finite grid of $T$ points, both $MSABD(x;\mathcal{X})$ and $SABD(x;\mathcal{X})$ are invariant under scaling and shifting transformations of the functional image space:
\begin{equation*}
\begin{aligned}
    &SABD(x;\mathcal{X}) = SABD(ax+b;\,a\mathcal{X}+b),\\
&MSABD(x;\mathcal{X}) = MSABD(ax+b;\,a\mathcal{X}+b),
\end{aligned}
\end{equation*}
where $a \in \mathbb{R}$ is a nonzero scaling factor and $b \in \mathbb{R}$ is a shift factor.
\end{theorem}

\begin{figure}[h]
	\centering
		\includegraphics[scale=0.6]{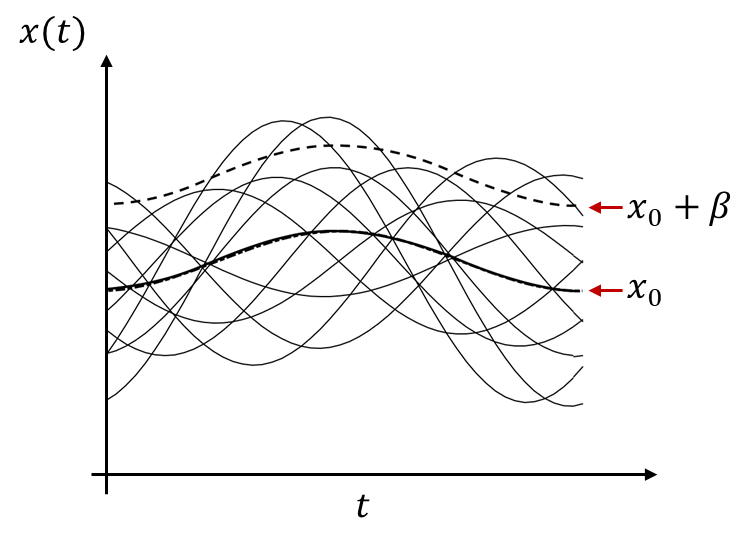}
	\caption{ $MSABD$ monotonicity in a symmetric distribution.}
	\label{figure_shift_center_monotone}
\end{figure}

Next, we study the properties of $MSABD(x;\mathcal{X}')$ when the entire stochastic process is centrally symmetric about a curve $x_0$. Theorem \ref{thm:monotonicity} shows that $MSABD(x_0+\beta;\mathcal{X}')$ attains its maximum along the vertical-shift family at $\beta=0$ and is non-increasing as $|\beta|$ grows. Figure \ref{figure_shift_center_monotone} illustrates this property with an example.

\begin{theorem}[Monotonicity]
\label{thm:monotonicity}
Suppose $\mathcal X'-x_0\overset{d}{=}-(\mathcal X'-x_0)$ as random curves, and the marginal distribution at every grid point is continuous. For a fixed positive scale $\sigma$ and either kernel in Definition~\ref{def:SAK}, $MSABD(x_0+\beta;\mathcal{X}')$ is a non-increasing function of $|\beta|$.
\end{theorem}

Finally, both $SABD$ and $MSABD$ satisfy the vanishing-at-infinity property in the shape-seminorm sense, as established in Theorem \ref{thm:vanishing_at_infinity}. 
This theorem concerns divergence in the shape seminorm and therefore excludes constant vertical shifts. For a fixed reference distribution, however, both population depths also vanish under diverging vertical shifts because band-inclusion probabilities tend to zero.

\begin{theorem}[Vanishing at Infinity]
\label{thm:vanishing_at_infinity}
For a stochastic process $\mathcal X$ with finite shape seminorm almost surely, evaluated on a fixed grid of $T$ points with a fixed positive scale $\sigma$, both $MSABD(x;\mathcal{X})$ and $SABD(x;\mathcal{X})$ approach $0$ as $\|x\|_s$ tends to infinity:
\begin{equation*}
\begin{aligned}
&SABD(x;\mathcal{X}) \;\to\; 0 \quad \text{as} \quad \|x\|_{s}\to \infty,\\
    &MSABD(x;\mathcal{X}) \;\to\; 0 \quad \text{as} \quad \|x\|_{s}\to \infty.
\end{aligned}
\end{equation*}
\end{theorem}

The three properties established above highlight the stable behavior of $SABD$ and $MSABD$. By comparison, the fully inclusion-based methods, $BD$ and $SABD$, do not satisfy the monotonicity property (Theorem~\ref{thm:monotonicity}). The reason is that the number of bands that completely contain a curve is not a monotone function of its displacement from the center: a small shift may cause some bands to start enclosing the curve while others cease to do so, leading to non-monotone behavior. Moreover, while both $MBD$ and $MSABD$ are based on partial band inclusion, only $MSABD$ satisfies the vanishing-at-infinity property (Theorem \ref{thm:vanishing_at_infinity}). This difference arises from the shape-adaptive kernel in $MSABD$, which downweights bands according to the $FSD$. For example, on a fixed grid, a curve with an increasingly large deviation at one location may retain a positive $MBD$ contribution from the other locations, whereas $MSABD$ tends to zero when its shape seminorm diverges and the kernel weights vanish. Table~\ref{tab:properties} summarizes these theoretical properties across different band depths, emphasizing the advantages of the proposed shape-adaptive depths.

\begin{table}[!h]
\centering
\caption{Comparison of theoretical properties of different band depths.}
\label{tab:properties}
\scalebox{0.88}{
\begin{tabular}{lcccc}
\toprule
Property & $BD$ & $MBD$ & $SABD$  & $MSABD$ \\
\midrule
Restricted affine invariance (Theorem~\ref{thm:restricted_affine_invariance}) & $\checkmark$ & $\checkmark$ & $\checkmark$ & $\checkmark$ \\
Monotonicity (Theorem~\ref{thm:monotonicity}) & $\times$ & $\checkmark$& $\times$  & $\checkmark$ \\
Vanishing at infinity (Theorem~\ref{thm:vanishing_at_infinity}) & $\checkmark$ & $\times$& $\checkmark$  & $\checkmark$ \\
\bottomrule
\end{tabular}}
\end{table}

The monotonicity comparison is under the central-symmetry and marginal-continuity conditions of Theorem~\ref{thm:monotonicity}; vanishing at infinity is understood in the shape-seminorm sense.

In practice, functional depth measures are computed from finite samples rather than the entire population. As in classical statistical theory, one expects the empirical depths to converge to their population versions. In particular, the sample depths should approximate their population counterparts uniformly, and empirical depth maximizers over a compact candidate set should converge to the corresponding population maximizer under suitable conditions. The following theorem formalizes these consistency results.

\begin{theorem}[Consistency]
\label{thm:consistency}
Let $X_n=\{x_1,\ldots,x_n\}$ be i.i.d. realizations of $\mathcal X$, observed on a fixed grid $\{t_l\}_{l=1}^T$, and let $E\subset\mathbb R^T$ be compact. Suppose each marginal $\mathcal X(t_l)$ has a continuous distribution, and the pairwise distance $D=FSD(X_1,X_2)$ has a positive median $\sigma_0$ satisfying $\mathbb P(D\leq\sigma_0-\varepsilon)<1/2<\mathbb P(D\leq\sigma_0+\varepsilon)$ for every $\varepsilon>0$. Define population depths with scale $\sigma_0$ and empirical depths with the sample scale specified above. For $MSABD$, evaluate the partial-band inclusion proportion on this grid.

(i) (Uniform Consistency) For both $SABD$ and $MSABD$,
\[
\sup_{x\in E} \big|SABD_n(x;X_n)-SABD(x;\mathcal{X})\big| \;\xrightarrow{\text{a.s.}}\; 0,
\]
\[
\sup_{x\in E} \big|MSABD_n(x;X_n)-MSABD(x;\mathcal{X})\big| \;\xrightarrow{\text{a.s.}}\; 0.
\]

(ii) (Consistency of the Deepest Curve) Suppose that $SABD(\cdot;\mathcal X)$ (respectively, $MSABD(\cdot;\mathcal X)$) has a unique maximizer $m\in E$, and $m_n$ maximizes the corresponding empirical depth over $E$. Then
\[
\|m_n-m\|_\infty\;\xrightarrow{\text{a.s.}}\;0.
\]
\end{theorem}

\section{Numerical Studies} \label{sec:numerical}
This section evaluates the proposed functional depths from three complementary perspectives. Section~\ref{sec:sim-setup} describes the simulation setup. Section~\ref{sec:OD-sim} examines functional outlier detection, Section~\ref{sec:RM-sim} assesses robust mean estimation, and Section~\ref{sec:ablation} investigates the ablation study.

\subsection{Simulation Setup}\label{sec:sim-setup}

\begin{figure}[!h]
	\centering 
	\includegraphics[scale=0.48]{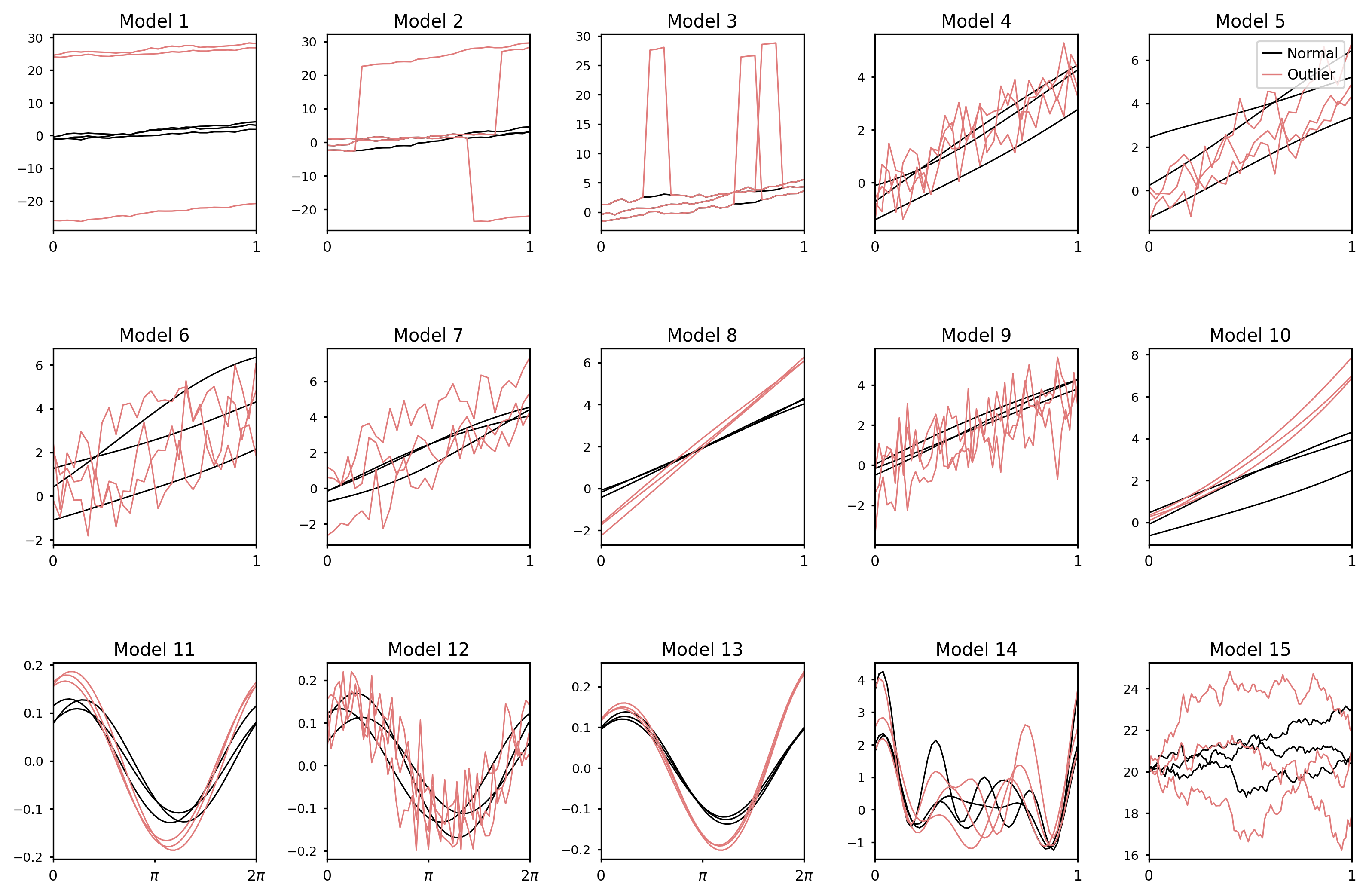}
	\caption{Three normal curves and three outlier curves generated by the 15 simulation models.}
	\label{outlier_models_plot}
\end{figure}

\paragraph{Data Generation}
We consider 15 simulation models adapted from previous studies \citep{lopez2009concept,rehage2014angle,sguera2016functional}. Model~1 introduces vertical magnitude shifts while preserving the underlying curve shape, whereas Models~2--15 exhibit various shape deviations, including localized changes, altered smoothness, and differences in temporal patterns. These models allow us to assess the proposed methods under both magnitude- and shape-dominant departures. Table~\ref{tab:outlier-spec} provides the data-generating processes, and Figure~\ref{outlier_models_plot} illustrates representative normal and outlying curves.

\begin{table}[!h]
\small\centering
\caption{Specifications of data generation for the 15 simulation models.}
\label{tab:outlier-spec}
\scalebox{0.72}{
\begin{tabular}{m{0.3cm}m{9cm}m{9cm}@{}}
\toprule
ID & Basic model & Outlier form   \\
\midrule
1 & \multirow{3}{*}{\parbox{8cm}{$x(t)=4t+e(t)$, where \red{$t_l=(l-1)/29$, $l=1,\ldots,30$,} and $e(t)\sim\mathcal{GP}(0,\gamma(s,t)=\exp\{-|t-s|\})$.}} & $y_{1}(t)=x(t)+25\sigma $, where $\sigma\in\{-1,+1\}$ ($p=0.5$ each); 
\\
2 &  & \red{$y_{2}(t)=x(t)+25\sigma\,\mathbf{1}\{t\geq U\}$, where $U\sim U(0,1)$;}  \\
3 &  & \red{$y_{3}(t_l)=x(t_l)+25\sigma\,\mathbf{1}\{L\leq l\leq L+2\}$, where $L$ is uniform on $\{1,\ldots,28\}$;} \\
\hline
4 & \multirow{4}{*}{\parbox{8cm}{$x(t)=4t+e(t)$, where \red{$t_l=(l-1)/29$, $l=1,\ldots,30$,} and $e(t)\sim\mathcal{GP}(0,\gamma(s,t)=\exp\{-(t-s)^2\})$.}} & $y_{4}(t)=x(t)$ with $e_{out}(t)\sim\mathcal{GP}(0,\gamma(s,t)=\exp\{-|t-s|^{0.1}\});$
\\
5 &  & $y_{5}(t)=x(t)$ with $e_{out}(t)\sim\mathcal{GP}(0,\gamma(s,t)=\exp\{-|t-s|^{0.3}\})$;\\
6 &  & $y_{6}(t)=x(t)$ with $e_{out}(t)\sim\mathcal{GP}(0,\gamma(s,t)=2\exp\{-|t-s|^{0.1}\})$; \\
7 &  & $y_{7}(t)=x(t)$ with $e_{out}(t)\sim\mathcal{GP}(0,\gamma(s,t)=2\exp\{-|t-s|^{0.3}\})$; \\
\hline
8 & \multirow{3}{*}{\parbox{8cm}{$x(t)=4t+e(t)$, where $t = 0,\frac{1}{50},\frac{2}{50},...,1$ and \red{$e(t)\sim\mathcal{GP}(0,\gamma(s,t)=0.25\exp\{-(t-s)^2\})$.}}} & $y_{8}(t)=(8t-2)+e(t)$;
\\
9 &  & $y_{9}(t)=x(t)+ \epsilon(t)$ with additive noise $\epsilon(t)\sim\mathcal{N}(0,1)$; \\
10 &  & \red{$y_{10}(t)=4(e^t-1)+e(t)$;}  \\
\hline
11 & \multirow{3}{*}{\parbox{8cm}{$x(t)=a \sin (t)+ b \cos (t) $, where \red{$t=0,\frac{2\pi}{50},\frac{4\pi}{50},\ldots,2\pi$,} and $ a,b \sim U(0.05,0.15) $.}} & $y_{11}(t)=x(t)$ with $b_{out}\sim U(0.15,0.17)$; 
\\
12 &  & $y_{12}(t)=x(t)+ \epsilon(t)$ with additive noise $\epsilon(t)\sim\mathcal{N}(0,(\frac{0.1}{2})^2)$; \\
13 &  & \red{$y_{13}(t)=a\sin(t)+b_{out}\exp(0.69t/(2\pi))\cos(t)$, with $b_{out}\sim U(0.1,0.15)$;} \\
\hline
14 & \red{$x(t)= b_{1}+ \sum \displaylimits_{l=1}^4 \left( b_{2l} \sin(2\pi lt) + b_{2l+1} \cos(2\pi lt) \right)$}, where $ t = 0,\frac{1}{50},\frac{2}{50},...,1$ and  $ \boldsymbol{b} \sim \mathrm{Beta}(2,2)$ (9-dim i.i.d.). & $y_{14}(t)=x(t)$ with $\boldsymbol{b}_{out} \sim \mathrm{Beta}(0.5,0.5)$ (9-dim i.i.d.); \\
\hline
15 & $\mathrm{d} x(t)=\log (x(t)) \mathrm{d}t + \sigma \mathrm{d} W(t)$, where $ t = 0,\frac{1}{100},\frac{2}{100},...,1$ and $ \sigma =1.5$. The initial value $ x(0)=20 $. $ W(t) $ is the Wiener process.  & $y_{15}(t)=x(t)$ with $\sigma_{out}=3$. \\
\bottomrule
\end{tabular}}
\end{table}

\paragraph{Comparison Benchmarks}
We implement four proposed variants: $SABD_{\infty}$ and $MSABD_{\infty}$ use $FSD_{\infty}$ based on the vertically aligned $L^\infty$ norm, while $SABD'$ and $MSABD'$ use the first-order differencing-based $FSD'$. For all variants, the maximum band size is fixed at $J=2$, the scale parameter $\sigma$ is the median of the pairwise $FSD$ values, and the Gaussian shape-adaptive kernel in Equation~(\ref{eq:kernel1}) is used. All depth computations employ the observation grids specified by their respective data-generating models. This design allows the proposed methods to respond to both smooth shape differences and rough structural deviations.

We compare the proposed shape-adaptive depths with four existing methods: the band depth ($BD$) and modified band depth ($MBD$) \citep{lopez2009concept}, introduced in Section~\ref{subsec:pre}, and the functional tangential angle pseudo-depth ($FUNTA$) and its robust variant ($rFUNTA$) \citep{kuhnt2016angle}, which characterize shape departures through tangent intersection angles. Their definitions are provided in Appendix~D. Together, these benchmarks represent inclusion-based and angle-based approaches to functional ranking.

\paragraph{Evaluation Criteria}
For functional outlier detection, each dataset contains 49 curves from the basic model and one outlying curve. We identify the lowest-depth curve as the outlier and evaluate performance by the detection rate, defined as the proportion of replications in which the true outlier is correctly identified. Each model is evaluated over $R=2500$ independent replications. \red{When $r$ curves share the minimum depth, a true outlier among them receives detection credit $1/r$, equivalent to uniform random tie-breaking.} The ablation study follows the same outlier-identification and evaluation protocol.

For robust mean estimation, we generate samples of $n=50$ curves, each independently replaced by an outlier with probability $q=0.1$\red{, conditional on at least one outlier occurring in each sample}. Let $x_{(1)},\ldots,x_{(n)}$ denote the curves ordered from highest to lowest depth. The depth-based $\alpha$-trimmed mean estimator is defined as
\begin{equation*}
\widehat m_n^\alpha(t)=\frac{1}{n-\lfloor n\alpha\rfloor}
\sum_{i=1}^{n-\lfloor n\alpha\rfloor}x_{(i)}(t),
\end{equation*}
where $0<\alpha<1$ and $\lfloor n\alpha\rfloor$ denotes the integer part of $n\alpha$. We set $\alpha=0.2$, so that the deepest $80\%$ of the sample contribute to the estimate. Let $m(t)$ be the uncontaminated population mean function. The integrated squared error (ISE) in replication $r$, evaluated on the observation grid $\{t_l\}_{l=1}^T$, and its average across replications are
\begin{align*}
\mathrm{ISE}^{(r)} &= \frac{1}{T}\sum_{l=1}^{T}
\left(\widehat m_{n,r}^{\alpha}(t_l)-m(t_l)\right)^2,\\
\mathrm{MISE} &= \frac{1}{R}\sum_{r=1}^{R}\mathrm{ISE}^{(r)}, \qquad R=2500.
\end{align*}
Smaller MISE indicates more accurate estimation. We also report the untrimmed sample mean as a benchmark and compare trimmed estimators using their MISE ratios relative to the untrimmed mean; ratios below one indicate improved accuracy.

\subsection{Functional Outlier Detection} \label{sec:OD-sim}
\begin{figure}[!h]
	\centering 
	\includegraphics[scale=0.77]{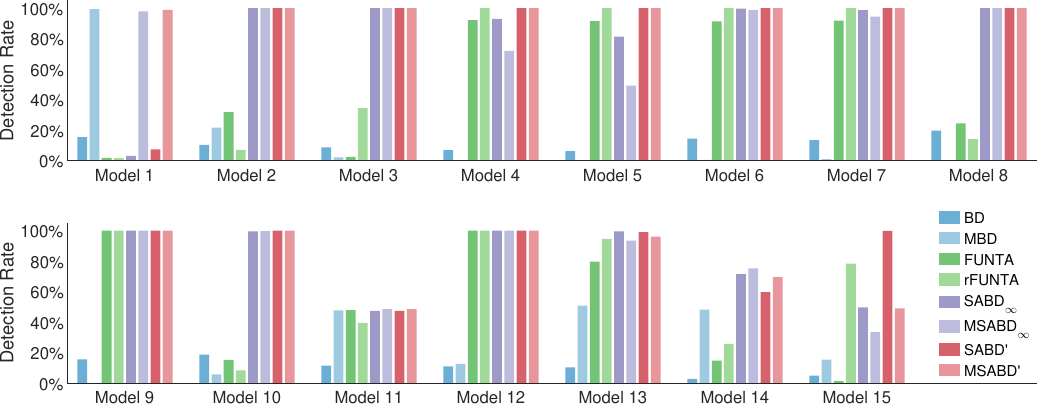} 
	\caption{Outlier detection rates across simulation models.}
	\label{Plots_of_Outlier_Detection_Rate}
\end{figure}

Figure~\ref{Plots_of_Outlier_Detection_Rate} and Table~\ref{Result OD Gaussian} report the outlier detection rates across the 15 simulation models. Several observations can be drawn as follows.

\begin{table}[!h]
	\centering
	\caption{Functional outlier identification across 15 simulation models (detection rates, \%).}
    \scalebox{0.82}{
	\begin{tabular}{ccccccccc}
		\toprule
		Model ID & {\small $BD$} & {\small $MBD$} & {\small $FUNTA$} & {\small $rFUNTA$} & {\small $SABD_{\infty}$} & {\small $MSABD_{\infty}$} & {\small $SABD'$} & {\small $MSABD'$} \\
		\midrule
		1  & 15.5 & \textbf{99.5} & 1.80 & 1.72 & 3.12 & 97.9 & 7.36 & 98.9 \\
		2  & 10.4 & 21.6 & 31.9 & 7.08 & \textbf{100} & \textbf{100} & \textbf{100} & \textbf{100} \\
		3  & 8.68 & 2.20 & 2.44 & 34.4 & \textbf{100} & \textbf{100} & \textbf{100} & \textbf{100} \\
		4  & 6.88 & 0 & 92.2 & \textbf{100} & 93.1 & 72.1 & \textbf{100} & \textbf{100} \\
		5  & 6.16 & 0.120 & 91.6 & \textbf{100} & 81.3 & 49.3 & \textbf{100} & \textbf{100} \\
		6  & 14.5 & 0.440 & 91.4 & \textbf{100} & 99.8 & 98.8 & \textbf{100} & \textbf{100} \\
		7  & 13.5 & 0.920 & 91.8 & \textbf{100} & 98.8 & 94.5 & \textbf{100} & \textbf{100} \\
		8  & 19.7 & 0.160 & 24.4 & 14.1 & \textbf{100} & \textbf{100} & \textbf{100} & \textbf{100} \\
		9  & 15.6 & 0.120 & \textbf{100} & \textbf{100} & \textbf{100} & \textbf{100} & \textbf{100} & \textbf{100} \\
		10 & 18.7 & 5.76 & 15.2 & 8.36 & 99.6 & 99.8 & \textbf{100} & \textbf{100} \\
		11 & 11.5 & 47.7 & 47.9 & 39.6 & 47.4 & \textbf{48.6} & 47.4 & \textbf{48.6} \\
		12 & 11.0 & 12.6 & \textbf{100} & \textbf{100} & \textbf{100} & \textbf{100} & \textbf{100} & \textbf{100} \\
		13 & 10.3 & 50.8 & 79.8 & 94.6 & \textbf{99.6} & 93.5 & 99.1 & 96.1 \\
		14 & 2.72 & 48.2 & 14.7 & 25.7 & 71.6 & \textbf{75.3} & 59.8 & 69.5 \\
		15 & 5.00 & 15.5 & 1.28 & 78.4 & 49.7 & 33.5 & \textbf{99.9} & 49.1 \\
		\bottomrule
	\end{tabular}}
	\label{Result OD Gaussian}
\end{table}

\begin{enumerate}[(1)]
    \item The proposed $SABD$ methods generally outperform the band-based depths ($BD$, $MBD$) and the angle-based pseudo-depths ($FUNTA$, $rFUNTA$), highlighting the effectiveness of shape-adaptive weighting in capturing both magnitude and shape characteristics. By contrast, band-based depths perform well only for magnitude shifts (Model 1), while angle-based depths are effective only for a limited range of shape variations.

    \item For the magnitude shifts in Model~1, $MBD$ performs strongly (99.5\%), while $MSABD_{\infty}$ and $MSABD'$ also attain high rates (97–99\%). In contrast, $FUNTA$ and $rFUNTA$ show no sensitivity to magnitude shifts, since tangent intersection angles are unaffected by pure vertical translations. \red{$BD$ suffers from full-band depth ties, while the $SABD$ variants do not substantially improve detection because shape-based weighting is invariant to pure vertical shifts.}

    \item Models 2 and 3 contain partial and peak outliers, where the deviation occurs only over a fraction of the domain. The $SABD$ variants achieve perfect detection (100\%), marking a substantial improvement over $BD$ and $MBD$. Although these are clear shape outliers, the performance of $FUNTA$ and $rFUNTA$ are not desirable, as the localized nature of the deviation goes beyond what tangent intersection angles can capture.

    \item Within the $SABD$ family, $SABD'$ and $MSABD'$ show better results in noise-driven settings (Models~4–7) than $SABD_{\infty}$ and $MSABD_{\infty}$. This is expected, as incorporating first-order differencing in the underlying $FSD$ enhances sensitivity to rough structural deviations induced by noise. Moreover, in these settings, $SABD_{\infty}$ outperforms $MSABD_{\infty}$, as the unmodified band constraint is more shape sensitive.

    \item Model 11 is contaminated by less significant shape variations, making detection particularly difficult: the top-performing six methods all yield detection rates around only 48\%. Besides, Model 15, generated from a stochastic differential equation with higher variability, highlights the strength of $SABD'$, which achieves nearly perfect detection (99.9\%). This suggests that $SABD'$ is particularly effective in preserving depth-based rankings for diffusion-driven trajectories exhibiting irregular trends.
\end{enumerate}

\subsection{Robust Mean Estimation}
\label{sec:RM-sim}
\begin{figure}[!htbp]
	\centering 
	\includegraphics[scale=0.78]{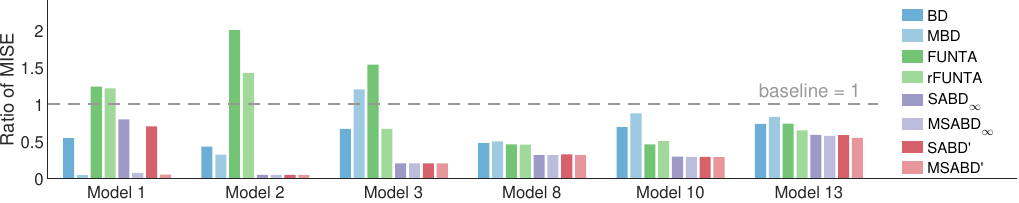}
	\caption{{Ratios of MISE relative to the untrimmed sample mean.}}
	\label{Plots_of_MISE_ration_over_sample_mean}
\end{figure}

\red{We select six representative models from Table~\ref{tab:outlier-spec} in which contamination increases the mean squared error of the untrimmed sample mean through variance inflation, bias, or both.} Table~\ref{Result RM Gaussian} reports the resulting MISE values, with the best performance in each model highlighted in bold. Figure~\ref{Plots_of_MISE_ration_over_sample_mean} presents the corresponding MISE ratios relative to the untrimmed sample mean.

\begin{table}[!h]
    \centering
    \caption{MISE of robust mean estimation across selected simulation models over 2500 replications (values for models 8 and 10 are shown in units of $10^{-2}$, and for model 13 in units of $10^{-5}$).}
    \scalebox{0.78}{
    \begin{tabular}{cccccccccc}
        \toprule
        {\footnotesize Model ID} & {\footnotesize Sample Mean} & {\footnotesize $BD$} & {\footnotesize $MBD$} & {\footnotesize $FUNTA$} & {\footnotesize $rFUNTA$} & {\footnotesize $SABD_{\infty}$} & {\footnotesize $MSABD_{\infty}$} & {\footnotesize $SABD'$} & {\footnotesize $MSABD'$} \\
        \midrule
        1   & 1.26 & 0.68 & \textbf{0.05} & 1.56 & 1.53 & 1.00 & 0.09 & 0.88 & 0.06 \\
        2   & 0.66 & 0.28 & 0.21 & 1.32 & 0.94 & \textbf{0.03} & \textbf{0.03} & \textbf{0.03}& \textbf{0.03} \\
        3   & 0.15 & 0.10 & 0.18 & 0.23 & 0.10 & \textbf{0.03} & \textbf{0.03} & \textbf{0.03} &\textbf{0.03} \\
        8 {\footnotesize ($\times 10^{-2}$)}   & 2.19 & 1.04 & 1.09 & 1.00 & 0.99 & \textbf{0.68} & \textbf{0.68} & 0.70 & \textbf{0.68} \\
        10 {\footnotesize ($\times 10^{-2}$)}  & 2.36 & 1.63 & 2.07 & 1.08 & 1.18 & 0.69 & 0.68 & 0.68 & \textbf{0.67} \\
        13 {\footnotesize ($\times 10^{-5}$)} & 6.29 & 4.61 & 5.20 & 4.63 & 4.06 & 3.67 & 3.60 & 3.65 & \textbf{3.43} \\
        \bottomrule
    \end{tabular}}
    \label{Result RM Gaussian}
\end{table}

Consistent with the findings in Section~\ref{sec:OD-sim}, the proposed $SABD$ family achieves the best overall performance, highlighting its robustness in capturing the center of the data. Among the baseline methods, $MBD$ performs particularly well for magnitude shifts (Model 1), achieving the lowest error, while our $MSABD'$ attains a nearly comparable performance. However, $MBD$ lacks robustness against shape variations with higher MISE values (Models 2, 3, 8, 10, and 13). In addition, angle-based depths ($ FUNTA, rFUNTA $) perform the worst in the presence of magnitude or sparse outliers (Models 1-3), yet outperform the traditional band-based depths ($BD$, $MBD$) in scenarios involving trend-altered outliers (Models 8, 10, and 13).

% =========================================================================
% Section 4.4  Ablation Study  (replaces the previous subsection, including
% Table 5 / tab:ablation).  Figure file: copy
%   test/ablation_study/results/ablation_main.pdf -> images/ablation_main.pdf
% All numbers are produced by test/ablation_study/run_ablation.m on exactly
% the datasets of Section 4.2 (same rng streams and outlier positions).
% =========================================================================

\subsection{Ablation Study}\label{sec:ablation}

To examine the contributions of band inclusion and shape-adaptive weighting, we consider two ablated variants of $MSABD'$. Removing the shape-adaptive weighting by setting $\kappa\equiv1$ in Equation~\eqref{eq:MSABD} recovers the classical $MBD$. Conversely, removing band inclusion by setting $\lambda_r(\cdot)\equiv1$ yields the kernel-only score
\begin{equation*}\label{eq:KFSD}
K\text{-}FSD(x;X_n)
=\binom{n}{2}^{-1}
\sum_{1\leq i_1<i_2\leq n}
\kappa(x;x_{i_1},x_{i_2}),
\end{equation*}
where $\kappa(x;x_{i_1},x_{i_2})$ is defined in Definition~\ref{def:SAK}. We denote its $FSD'$-based version by $K$-$FSD'$, using the same scale parameter and Gaussian kernel as $MSABD'$. These two variants isolate the respective contributions of shape-adaptive weighting and band inclusion. In particular, $K$-$FSD'$ measures shape similarity alone and is invariant to vertical shifts.

\begin{figure}[!htbp]
    \centering
    \includegraphics[width=0.7\textwidth]{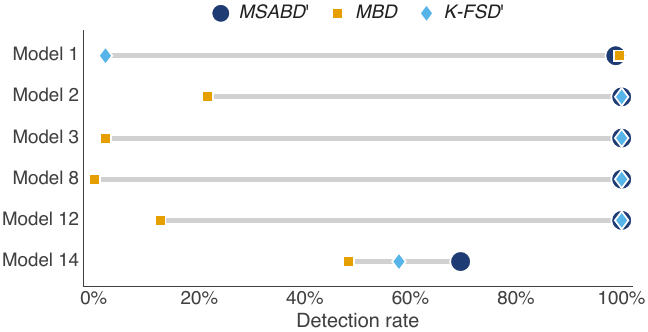}
    \caption{Ablation results for $MSABD'$ across six simulation models.}
    \label{fig:ablation}
\end{figure}

Figure~\ref{fig:ablation} compares the detection rates of the three methods across six representative models. For the magnitude shift in Model~1, $K$-$FSD'$ achieves only 2.2\%, whereas $MBD$ and $MSABD'$ attain 99.5\% and 98.9\%, respectively. In contrast, for the shape deviations in Models~2, 3, 8, and 12, $MBD$ achieves only 0.16--21.6\%, while both $K$-$FSD'$ and $MSABD'$ achieve 100\%. For the Fourier-coefficient perturbations in Model~14, $MSABD'$ achieves the highest detection rate (69.5\%), outperforming both $MBD$ (48.2\%) and $K$-$FSD'$ (57.8\%). These results demonstrate the complementary roles of the two components: band inclusion preserves sensitivity to magnitude shifts, while shape-adaptive weighting enhances discrimination of shape deviations. Their combination enables $MSABD'$ to achieve more balanced performance across different types of outliers.

\section{Case Studies} \label{sec:case}
In this section, we evaluate the performance of the proposed $SABD$ family in two real-world applications. Section~\ref{subsec:meat} considers near-infrared spectra of meat samples, where depth-based rankings can help prioritize samples for quality-control testing. Section~\ref{subsec:nox} examines daily \red{$NO_x$ emission profiles}, where rankings can support the identification of atypical daily patterns for environmental monitoring.

\subsection{Meat Spectra for Quality Control}\label{subsec:meat}
\begin{figure}[h]
  \centering
  \subfloat[50 low-fat samples.]
    {\includegraphics[scale=0.69]{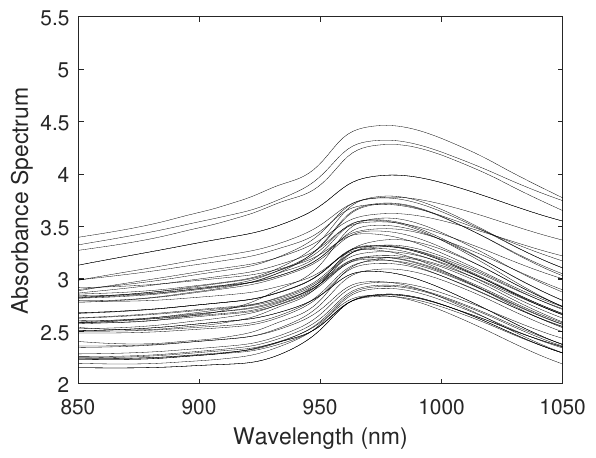}}
    \subfloat[50 high-fat samples.]
    {\includegraphics[scale=0.69]{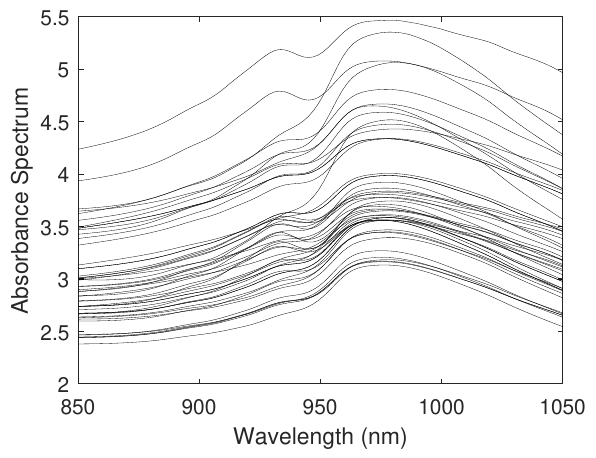}}
    \caption{{Spectral curves for meat samples.}}
	\label{real_data_plot}
\end{figure}

The first dataset \citep{ferraty2003curves,villa2005support} originates from the food industry and consists of near-infrared absorbance spectrum curves of finely chopped meat samples. Each spectrum is recorded at 100 equally spaced wavelengths between 850 and 1050 $nm$. The dataset is divided into two groups according to the level of fat content: high-fat samples (fat content greater than $20\%$, 77 samples) and low-fat samples (fat content less than $20\%$, 138 samples). As illustrated in Figure~\ref{real_data_plot}, the two groups exhibit clear shape differences: spectra of high-fat samples sometimes show two local maxima, whereas those of low-fat samples typically display only one.

In meat processing quality control, spectroscopy is routinely used to flag potentially off-spec batches for confirmatory and costly lab assays such as wet chemistry or chromatography tests. A depth ranking provides a budget-aware sampling policy: with $k$ assays available, the $k$ lowest-depth spectra are prioritized for subsequent confirmatory tests. To evaluate whether depth rankings indeed place high-fat samples at the bottom, we treat them as outliers and conduct $2500$ replications, each with 49 low-fat and 1 high-fat spectrum; the curve with the lowest depth is classified as the outlier. The detection rate serves as the performance criterion (see Table~\ref{real data result Gaussian}).

\begin{table}[!h]
\centering
\caption{Outlier detection results on the meat spectra dataset.}
\scalebox{0.88}{
\begin{tabular}{ccccccccc}
\toprule
& {\footnotesize $BD$} & {\footnotesize $MBD$} & {\footnotesize $FUNTA$} & {\footnotesize $rFUNTA$} & {\footnotesize $SABD_{\infty}$} & {\footnotesize $MSABD_{\infty}$} & {\footnotesize $SABD'$} & {\footnotesize $MSABD'$} \\
\midrule
Fat data & 2.96\% & 4.56\% & 39.6\% & \textbf{63.6\%} & 11.8\% & 10.6\% & 50.9\% & 48.1\% \\
\bottomrule
\end{tabular}}
\label{real data result Gaussian}
\end{table}

The best detection rate is achieved by $rFUNTA$ (63.6\%), followed by $SABD'$ (50.9\%) and $MSABD'$ (48.1\%), whereas $BD$ and $MBD$ lose discriminative power. This indicates that shape outliers from high-fat spectra can be captured either by angle-based measures or by our shape-adaptive depths. Notably, angle-based pseudo-depths are not scale-invariant, so their performance may vary across instruments, while the proposed depths remain robust to rescaling. With a fixed confirmatory budget of $k=1$ assays per 50 spectra, replacing $BD$ by $SABD'$ increases the chance that the single assay is allocated to a high-fat sample, \red{illustrating the potential value of depth rankings for prioritizing confirmatory tests.}

\subsection{Daily \red{$NO_x$ Emission} Monitoring}\label{subsec:nox}
\begin{figure}[h]
  \centering
  \subfloat[35 non-working-day samples.]
    {\includegraphics[scale=0.69]{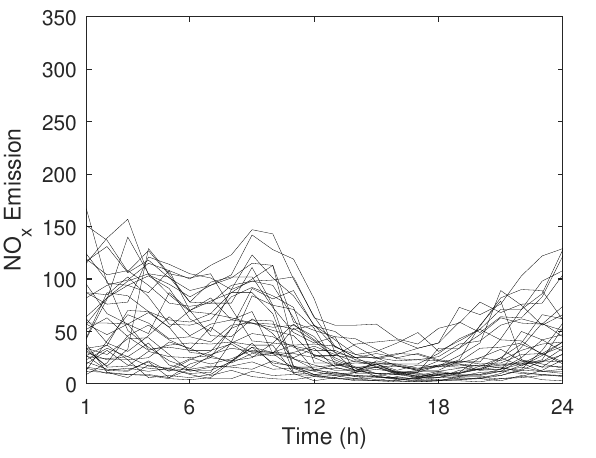}}
    \subfloat[35 working-day samples.]
    {\includegraphics[scale=0.69]{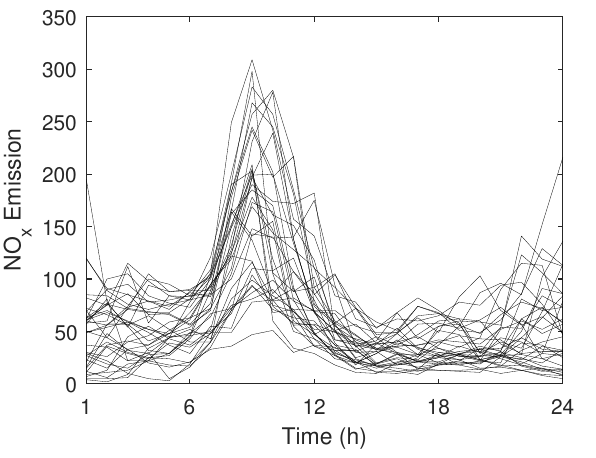}}
    \caption{\red{$NO_x$ emission dataset.}}
	\label{nox_illustration}
\end{figure}

The second dataset \citep{febrero2008outlier} consists of daily \red{$NO_x$ emission profiles} recorded every hour in an industrial area near Poblenou (Barcelona) and is available in the R package \texttt{fda.usc} \citep{febrero2012statistical}. The dataset contains 115 curves collected between February 23 and June 26, 2005, and is categorized into working-day and non-working-day curves. Following \cite{sguera2016functional}, we remove several obvious anomalies: days 11–16 and 37–38 from the working-day class, and days 5, 7, 20, and 21 from the non-working-day class. Finally, we retain 68 working-day curves and 35 non-working-day curves, as shown in Figure~\ref{nox_illustration}. Compared with non-working-day curves, working-day curves exhibit a pronounced peak around 7–8 a.m. and overall higher magnitudes, which can be explained by increased motor vehicle and industrial activity on working days.

\red{In environmental monitoring, depth-based rankings can help identify daily profiles that differ from a chosen reference group and may warrant further examination.} 
\red{To evaluate whether the depths distinguish commuting-related patterns (7--8 a.m.), we treat working-day curves as departures from non-working-day reference profiles and run $2500$ replications, each with 35 non-working-day and 1 working-day curve.} 
The lowest-depth curve in each replication is classified as the outlier, and the detection rate is used as the performance criterion (Table~\ref{nox_results}).

\begin{table}[!h]
\centering
\caption{Outlier detection results on the \red{$NO_x$ emission dataset}.}
\scalebox{0.88}{
\begin{tabular}{ccccccccc}
\toprule
& {\footnotesize $BD$} & {\footnotesize $MBD$} & {\footnotesize $FUNTA$} & {\footnotesize $rFUNTA$} & {\footnotesize $SABD_{\infty}$} & {\footnotesize $MSABD_{\infty}$} & {\footnotesize $SABD'$} & {\footnotesize $MSABD'$} \\
\midrule
$NO_x$ data & 4.36\% & 10.6\% & 4.12\% & 0.76\% & \textbf{61.4\%} & 49.8\% & 24.1\% & 32.8\% \\
\bottomrule
\end{tabular}}
\label{nox_results}
\end{table}

The proposed shape-adaptive depths achieve the highest detection rates, with $SABD_{\infty}$ (61.4\%) and $MSABD_{\infty}$ (49.8\%) outperforming all baselines. In contrast, $FUNTA$ and $rFUNTA$ perform poorly because the working-day curves do not create strong intersection angles relative to non-working-day curves. \red{These results suggest that shape-adaptive depths can distinguish daily profiles with different magnitude and shape patterns in this reference-based comparison. Such rankings may help prioritize atypical profiles for follow-up analysis and monitoring decisions.}
%  A practical implementation is to set $\tau$ by fixing the false-positive rate on non-working days (e.g., 5\%) and then measure the lift in true alerts, for which $SABD_{\infty}$ yields the largest improvement among band-based depths.

\section{Conclusions}\label{sec:conclusion}
This work advances the study of depth-based ranking for functional data by addressing the persistent challenge of jointly capturing magnitude and shape variation. We introduced the concept of functional shape distance and incorporated it into shape-adaptive band depths ($SABD$ and $MSABD$), thereby preserving the interpretability of band-based methods while substantially improving sensitivity to shape differences among curves. \red{We established restricted affine invariance, vertical-shift monotonicity, vanishing depth under diverging shape discrepancies, and fixed-grid consistency under suitable conditions. Simulations and real-data studies showed strong performance in several outlier-ranking and robust mean estimation settings.}

Along this direction, there are several issues worthy of further investigation. First, the framework can be extended to multivariate functional data, where shape-adaptive depths can better capture between-function correlation while producing reliable rankings of curves that differ in shape. Second, it would be valuable to study how depth-based rankings can be embedded into other decision-support systems, such as prioritizing inspections, allocating resources under capacity constraints, or designing early-warning mechanisms in monitoring applications.

\section*{Data Availability Statement}
The data and code supporting the findings of this study will be made available in a public repository upon publication of the article. The repository link and access information will be provided in the final published version.

\section*{Declaration of generative AI and AI-assisted technologies in the manuscript preparation process}

During the preparation of this work, the authors used OpenAI's ChatGPT to improve the language and readability of the manuscript and to assist in reviewing mathematical derivations and proofs. After using this tool, the authors reviewed and edited the content as needed and take full responsibility for the content of the published article.

% The supplementary appendix is a separate compilable document (appendix.tex).
\bibliographystyle{elsarticle-harv}
\bibliography{bibliography}
\end{document}

\title{Appendices for ``Enhancing Functional Data Rankings with Shape-Adaptive Band Depths''}
\author{}
\date{}
\maketitle
\vspace{-60pt}
\appendix
% The appendix is independent of main.tex; theorem numbers are cited in prose.
\section{Proof of Theorem 1}\label{SD_property_proof}
In this section, we show that functional shape distance $FSD(\cdot,\cdot)$ constructed by a shape-preserving seminorm $\| \cdot \|_s$ satisfies Properties (P1)--(P6) in Definition~4. The zero, absolute-homogeneity, and triangle-inequality axioms of a seminorm imply Properties (P1)--(P3):
\[\|0\|_s=0 \Longrightarrow FSD(x_1,x_1)=0,\]
\[\|\nu\|_s=\|-\nu\|_s \Longrightarrow FSD(x_1,x_2)=FSD(x_2,x_1),\]
\[\|\nu+\omega\|_s\leq \|\nu\|_s+\|\omega\|_s \Longrightarrow FSD(x_1,x_3)\leq FSD(x_1,x_2)+FSD(x_2,x_3),\]
where $x_i,i=1,2,3$ are functional curves defined over the continuum $I$. We now establish Properties (P4)–(P6).
\begin{enumerate}
	\item (P4) Homogeneity. 
    
    By the homogeneity of a seminorm,
	\[ \|c\cdot \nu\|_s=|c| \cdot\| \nu\|_s .\]
	Thus the induced FSD satisfies:
	\begin{align*}
	 FSD(ax_1,ax_2)
	= \|a(x_1-x_2)\|_s
	=  |a|\cdot\|(x_1-x_2)\|_s
	=  |a| \cdot FSD(x_1,x_2).
	\end{align*}
    \item (P5) Scaling monotonicity.
	
    Based on the shape distance definition and homogeneity property, for $0<a<1$, we have
	\begin{align*}
	&FSD(a(x_1-x_2)+x_2,x_2)
	=\|a(x_1-x_2)+x_2-x_2\|_s\\
	=&\|a(x_1-x_2)\|_s
	=|a|\cdot \|(x_1-x_2)\|_s
	=|a|\cdot FSD(x_1,x_2)
	\leq  FSD(x_1,x_2).
	\end{align*}
        The inequality is strict if $FSD(x_1,x_2)>0$, and becomes equality when $FSD(x_1,x_2)=0$, as required for a pseudometric.
	\item (P6) Translation invariance.

    Since
	\[\|x_1-x_2\|_s=\|(x_1+x_3)-(x_2+x_3)\|_s,\]
    it follows that
	\[FSD(x_1,x_2)=FSD(x_1+x_3,x_2+x_3).\]
	If the seminorm $\|\cdot\|_s $ satisfies the shape-preserving condition: $\|\nu \|_s=\|\nu+k \|_s$, then a stronger form of translation invariance holds:
	\begin{align*}
	&FSD(x_1,x_2)
	=\|x_1-x_2\|_s\\
	=&\|x_1+x_3-(x_2+x_3)+k_1-k_2\|_s \\
	=& FSD(x_1+k_1+x_3,x_2+k_2+x_3).
	\end{align*}
\end{enumerate}

For the differencing construction in Definition~6, the map $z\mapsto\|\Delta z\|_\infty$ is nonnegative, absolutely homogeneous, and subadditive because $\Delta$ is linear and $\|\cdot\|_\infty$ is a norm. Moreover, $\Delta(z+k)=\Delta z$ for any constant $k$, so this seminorm is shape-preserving. It therefore induces $FSD'$ and satisfies the same six properties; no separate assumptions on $FSD'$ are needed in Theorem~1.

\section{Proofs of Theoretical Properties}
\label{weighted depth property proof}
\subsection{Proof of Theorem 2}
Provided a stochastic process $\mathcal X$ and a curve $x$ observed on a finite grid of $T$ points, i.e., $x=\left\{x\left(t_l\right)\right\}_{l=1}^T \in \mathbb{R}^T$. Consider its restricted affine transformation given by $\left\{a x\left(t_l\right)+\right. b\}_{l=1}^T$, where $a \in \mathbb{R}$ is a nonzero scaling factor and $b \in \mathbb{R}$ a parallel shift. For two reference curves $x_u, x_v \in \mathcal{X}$, we have for each grid point $t_l$ :
$$
x\left(t_l\right) \in\left[\min \left(x_u\left(t_l\right), x_v\left(t_l\right)\right), \max \left(x_u\left(t_l\right), x_v\left(t_l\right)\right)\right] \Longleftrightarrow 
$$
$$
a x\left(t_l\right)+b \in\left[\min \left(a x_u\left(t_l\right)+b, a x_v\left(t_l\right)+b\right), \max\left(a x_u\left(t_l\right)+b, a x_v\left(t_l\right)+b\right)\right] .
$$

Hence,
$$
x \subseteq B\left(x_u, x_v\right) \Longleftrightarrow a x+b \subseteq B\left(a x_u+b, a x_v+b\right) .
$$

Moreover,
$$
FSD\left(a x_1+b, a x_2+b\right)=|a| \cdot FSD\left(x_1, x_2\right),
$$
and since the scale parameter $\sigma$ scales by $|a|$ as well, the normalized maximum shape distance (MSD) is unchanged. Therefore, the kernel weight $\kappa(\cdot)$ remains invariant.

By the definitions of SABD and MSABD, it follows that
$$
SABD(x ; \mathcal{X})=SABD(a x+b ; a \mathcal{X}+b), \quad MSABD(x ; \mathcal{X})=MSABD(a x+b ; a \mathcal{X}+b).
$$

This proves the asserted invariance on the observation grid. The same argument applies to the zero-scale convention: all pairwise $FSD$ values remain zero after an affine transformation, and whether a target-to-boundary $FSD$ equals zero is unchanged.

\subsection{Proof of Theorem 3}
Let $U,V$ be independent curves from $\mathcal X'$, and write $U^*=2x_0-U$. By the assumed process-level central symmetry, $U\overset d=U^*$. Fix $\sigma>0$. For the vertical-shift family $x_\beta=x_0+\beta$, translation invariance of the shape-preserving seminorm gives
\[
FSD(x_\beta,U)=FSD(x_0,U).
\]
Put $R(U)=FSD(x_0,U)/\sigma$. Both proposed kernels are differentiable, non-increasing, satisfy $\kappa(0)=1$ and $\kappa(\infty)=0$, and have $g(s):=-\kappa'(s)\geq0$. Therefore their weights have the layer-cake representation
\begin{align*}
\kappa\!\left(\max\{R(U),R(V)\}\right)
&=\int_{\max\{R(U),R(V)\}}^\infty g(s)\,ds\\
&=\int_0^\infty g(s)\,\mathbf1\{R(U)\leq s\}\mathbf1\{R(V)\leq s\}\,ds.
\end{align*}
For any $s$ with $p_s:=\mathbb P\{R(U)\leq s\}>0$, let $P_s$ be the conditional law of $U$ given $R(U)\leq s$, and denote its CDF at grid point $t_l$ by $F_{s,l}$. Since
\[
R(U^*)=\|x_0-(2x_0-U)\|_s/\sigma=R(U),
\]
conditioning preserves central symmetry. Hence the marginal law $F_{s,l}$ is symmetric about $x_0(t_l)$. It is continuous because the unconditional marginal law has no atoms.

At a fixed grid point, two independent curves sampled from $P_s$ form an interval containing $x_0(t_l)+\beta$ with probability
\[
2F_{s,l}\bigl(x_0(t_l)+\beta\bigr)
 \left[1-F_{s,l}\bigl(x_0(t_l)+\beta\bigr)\right].
\]
By continuity and symmetry, this quantity is an even function of $\beta$; for $\beta\geq0$, its CDF argument is non-decreasing from $1/2$, so the expression is non-increasing. Using independence of $U,V$, Tonelli's theorem, and the grid-average form of modified band inclusion now yields
\begin{align*}
MSABD(x_0+\beta;\mathcal X')
=\frac1T\sum_{l=1}^T \int_0^\infty &g(s)p_s^2
 2F_{s,l}\bigl(x_0(t_l)+\beta\bigr)\\[-2mm]
&\quad\times\left[1-F_{s,l}\bigl(x_0(t_l)+\beta\bigr)\right]ds.
\end{align*}
We assign a zero contribution to $s$ with $p_s=0$. Every integrand is non-increasing in $|\beta|$, and $g(s)p_s^2\geq0$. Consequently, $MSABD(x_0+\beta;\mathcal X')$ is also non-increasing in $|\beta|$, completing the proof.

\subsection{Proof of Theorem 4}
Let $U,V$ be independent realizations of $\mathcal X$, and let $x^{(m)}$ be any sequence of target curves satisfying $\|x^{(m)}\|_s\to\infty$. The reverse triangle inequality for the seminorm gives
\[
FSD(x^{(m)},U)=\|x^{(m)}-U\|_s
\geq\|x^{(m)}\|_s-\|U\|_s.
\]
Since $\|U\|_s<\infty$ almost surely, $FSD(x^{(m)},U)\to\infty$ almost surely; the same holds for $V$. With the fixed scale $\sigma>0$, it follows that
\[
\kappa\!\left(\frac{\max\{FSD(x^{(m)},U),FSD(x^{(m)},V)\}}{\sigma}\right)\longrightarrow0
\quad\text{almost surely}.
\]
Both proposed kernels are bounded between $0$ and $1$. Moreover, the full-band indicator for $SABD$ and the partial-inclusion proportion for $MSABD$ lie in $[0,1]$. Thus each population-depth integrand is bounded by $1$ and converges almost surely to zero. The dominated convergence theorem yields
\[
SABD(x^{(m)};\mathcal X)\to0,
\qquad MSABD(x^{(m)};\mathcal X)\to0.
\]
The conclusion holds along every sequence with $\|x^{(m)}\|_s\to\infty$, proving vanishing at infinity.

\subsection{Proof of Theorem 5}
Write $Z_i=(x_i(t_1),\ldots,x_i(t_T))\in\mathbb R^T$. For independent copies $U,V$ of $Z_1$, let $D=FSD(U,V)$, let $G(r)=\mathbb P(D\leq r)$, and denote the sample pairwise median by $\widehat\sigma_n$. For any fixed $r$, the empirical pairwise CDF
\[
G_n(r)={\binom n2}^{-1}\sum_{1\leq i<j\leq n}
 \mathbf1\{FSD(Z_i,Z_j)\leq r\}
\]
is a bounded U-statistic, so $G_n(r)\to G(r)$ almost surely by the strong law for U-statistics. For each $\varepsilon>0$, the assumed separation of the median yields
\[
G(\sigma_0-\varepsilon)<\tfrac12<G(\sigma_0+\varepsilon).
\]
Consequently, almost surely, $\sigma_0-\varepsilon<\widehat\sigma_n\leq\sigma_0+\varepsilon$ eventually. Taking a countable sequence $\varepsilon\downarrow0$ shows $\widehat\sigma_n\to\sigma_0>0$ almost surely. Therefore the zero-median convention is not invoked for sufficiently large $n$, almost surely.

First fix the population scale $\sigma_0$. For either $SABD$ or $MSABD$, write the corresponding order-two kernel as
\[
h_x(u,v)=\kappa\!\left(
  \frac{\max\{FSD(x,u),FSD(x,v)\}}{\sigma_0}\right)q_x(u,v),
\]
where $q_x(u,v)$ is the full-band indicator for $SABD$, or the average of the $T$ coordinatewise inclusion indicators for $MSABD$. Thus $0\leq h_x\leq1$, the empirical depth at fixed scale is the U-statistic $U_nh_x$, and the population depth is $Ph_x=\mathbb Eh_x(U,V)$. For either kernel in Definition~7, $\kappa$ is Lipschitz on $[0,\infty)$, with some constant $L_\kappa$. Since the shape seminorm is continuous on the finite-dimensional observation space, there is a constant $C_T<\infty$ such that $FSD(x,y)\leq C_T\|x-y\|_\infty$. Hence the weight factor varies by at most
\[
\frac{L_\kappa C_T}{\sigma_0}\|x-y\|_\infty
\]
when the target changes from $x$ to $y$.

The indicator can change only if at least one of the two band boundaries lies within $\|x-y\|_\infty$ of a target coordinate. Therefore, whenever $\|x-y\|_\infty\leq\delta$,
\begin{align*}
|h_x(u,v)-h_y(u,v)|
\leq{}&\frac{L_\kappa C_T}{\sigma_0}\delta\\
&+\sum_{l=1}^T \left(\mathbf1\{|u_l-y_l|\leq\delta\}
                 +\mathbf1\{|v_l-y_l|\leq\delta\}\right).
\end{align*}
The same bound holds for both types of band inclusion. Because every marginal CDF is continuous,
\[
\omega(\delta):=\max_{1\leq l\leq T}\sup_{a\in\mathbb R}
\mathbb P(|Z_{1l}-a|\leq\delta)\longrightarrow0
\quad\text{as }\delta\downarrow0.
\]
For each $\delta>0$, choose a finite $\delta$-net $\{y_1,\ldots,y_N\}$ of the compact set $E$. The strong law for U-statistics gives $U_nh_{y_j}\to Ph_{y_j}$ almost surely at every net point. For any $x\in E$, choose $y_j$ with $\|x-y_j\|_\infty\leq\delta$. Applying the preceding inequality with $y=y_j$ bounds the difference between $U_nh_x$ and $U_nh_{y_j}$ by the Lipschitz term and sums of empirical frequencies of fixed windows $\{|Z_{il}-y_{jl}|\leq\delta\}$. Each such frequency converges almost surely to its probability by the ordinary strong law, and the probabilities are at most $\omega(\delta)$. The analogous bound holds for $|Ph_x-Ph_{y_j}|$. Consequently,
\[
\limsup_{n\to\infty}\sup_{x\in E}|U_nh_x-Ph_x|
\leq\frac{2L_\kappa C_T}{\sigma_0}\delta+4T\omega(\delta)
\quad\text{almost surely}.
\]
Taking a sequence $\delta\downarrow0$ proves uniform almost-sure consistency at the fixed scale $\sigma_0$.

It remains to restore the sample-dependent scale. Since $\widehat\sigma_n\to\sigma_0>0$ and each proposed kernel is continuous, bounded, and tends to zero at infinity,
\[
\sup_{r\geq0}\left|\kappa(r/\widehat\sigma_n)
                -\kappa(r/\sigma_0)\right|\longrightarrow0
\quad\text{almost surely}.
\]
(The uniformity follows by restricting first to a large compact interval of $r$ and then using the common vanishing tails.) Since the inclusion factors do not exceed $1$, this supremum also bounds the difference between the empirical depths with scales $\widehat\sigma_n$ and $\sigma_0$, uniformly over $E$. This proves both assertions in part (i).

For part (ii), the population depths are continuous on $E$: the weights are continuous in $x$, and the inclusion indicators converge whenever no reference coordinate equals the target coordinate, an event of probability one by marginal continuity. Dominated convergence then applies. Their empirical versions are upper semicontinuous on $E$, since each inclusion event is closed and weights are nonnegative and continuous, so empirical maximizers exist by compactness. Fix $\varepsilon>0$. By uniqueness of $m$ and compactness of $E$, continuity of the population depth gives a positive gap
\[
D(m;\mathcal X)-\sup_{\substack{x\in E\\\|x-m\|_\infty\geq\varepsilon}}D(x;\mathcal X)>0
\]
whenever the set in the supremum is nonempty. Uniform consistency from part (i) implies that eventually an empirical maximizer cannot lie in that set. Thus $\|m_n-m\|_\infty\to0$ almost surely for $SABD$ or $MSABD$, as claimed.

\section{Derivations of $k^\star$ in Definition~5}
Let $d(t_l) = x_1(t_l) - x_2(t_l)$ for $l = 1,\ldots,T$. 
The alignment constant $k^\star$ minimizes the $p$-norm-based functional shape distance:
\[
k^\star = \arg\min_{k \in \mathbb{R}} \|d + k\|_p
= \arg\min_{k \in \mathbb{R}} \left(\sum_{l=1}^{T} |d(t_l) + k|^p\right)^{1/p}.
\]

Since the $p$-th root is monotone, minimizing $\|d + k\|_p$ is equivalent to minimizing 
$\sum_{l=1}^{T} |d(t_l) + k|^p$. 
We derive the optimal $k^\star$ for common values of $p$ as follows.

For $p=1$, 
\[
k^\star_1 = \arg\min_{k} \sum_{l=1}^T |d(t_l) + k|.
\]

The subgradient with respect to $k$ is 
\[
\partial_k \sum_{l=1}^T |d(t_l) + k| = \sum_{l=1}^T \operatorname{sign}(d(t_l) + k),
\]
\red{where $\operatorname{sign}(0)=[-1,1]$ is understood in the set-valued subgradient sense,} and the minimizer occurs when this subgradient contains zero. 
That is,
\[
\sum_{l=1}^T \mathbf{1}\{d(t_l) + k < 0\} \le \tfrac{T}{2} \le 
\sum_{l=1}^T \mathbf{1}\{d(t_l) + k \le 0\}.
\]

Hence, $-k^\star_1$ is the median of $\{d(t_l)\}$\red{ (any value between the two middle order statistics is admissible when $T$ is even)}, or equivalently,
\[
k^\star_1 = -\operatorname{median}(d(t_1),\ldots,d(t_T)).
\]

For $p=2$, 
\[
k^\star_2 = \arg\min_{k} \sum_{l=1}^T (d(t_l) + k)^2.
\]

Taking the derivative and setting it to zero gives
\[
\frac{\partial}{\partial k} \sum_{l=1}^T (d(t_l) + k)^2 
= 2\sum_{l=1}^T (d(t_l) + k) = 0,
\]
which yields
\[
k^\star_2 = -\frac{1}{T}\sum_{l=1}^T d(t_l) = -\bar{d}.
\]

For $p=\infty$, 
\[
k^\star_\infty = \arg\min_{k} \max_{1\le l \le T} |d(t_l) + k|.
\]

Let $a = \min_l d(t_l)$ and $b = \max_l d(t_l)$. 
To minimize the maximum absolute deviation, $k$ should center the range symmetrically around zero:
\[
-b - k = a + k 
\quad \Rightarrow \quad 
k^\star_\infty = -\tfrac{1}{2}(a + b)
= -\tfrac{1}{2}\big(\min_l d(t_l) + \max_l d(t_l)\big).
\]

Therefore, the alignment constants admit the following closed-form expressions:
\[
k^\star_{1} = -\operatorname{median}(d(t_1),\ldots,d(t_T)), \quad
k^\star_{2} = -\bar{d}, \quad
k^\star_{\infty} = -\tfrac{1}{2}\big(\max_l d(t_l) + \min_l d(t_l)\big).
\]

\section{Definition of $FUNTA$ and $rFUNTA$}
Kuhnt and Rehage~\cite{kuhnt2016angle} proposed the functional tangent angle ($ FUNTA $) pseudo-depth and its robust version $ rFUNTA $. These two pseudo-depths use the intersection tangent angles between the target curve $ x $ and the reference dataset $ X $ to measure the depth value.
 The existence of intersection angles is ensured through the centering operation. Intuitively, if the intersection angles tend to be large, the target curve is assumed to have a different trend than the reference curves, and thus will be assigned with a lower depth value.
 
 \begin{definition}[$ FUNTA $]\label{FUNTA}
 	Let $X_n = \{x_1, \ldots, x_n\}$ denote a sample of functional curves $X_n = \left\lbrace x_{1},x_{2},...,x_{n}\right\rbrace $ defined over the continuum $I$. Suppose that the target curve $x$ intersects each $x_i$ $(i=1,\ldots,n)$ \red{at locations $s_{i,k}$ on $I$ (possibly between observation grid points)} $(k=1,\ldots,m_i)$, with total intersections $\sum_{i=1}^{n} m_i = m$ \red{and $m>0$}. Let $\gamma$ denote the geometric angle (in radians) between the tangents of $x$ and $x_i$ at $s_{i,k}$. 
 	The angle-based pseudo-depth $FUNTA(x;X_n)$ is defined as:
 	\begin{equation}
 	FUNTA(x;X_n) =1-\red{\frac{1}{m\pi}} \sum_{i=1}^{n} \sum_{k=1}^{m_i} \gamma (x(s_{i,k}),x_i(s_{i,k})).
 	\end{equation}  
 \end{definition} 
 
 \begin{definition}[$ rFUNTA $]
 	Under the same notations in the Definition \ref{FUNTA}, the robust version angle-based functional depth $ rFUNTA(x;X_n) $ is defined as:
 	\begin{equation}
 	rFUNTA(x;X_n) =1-\frac{\operatorname{median}_{i=1,...,n} \Big(\max_{k} \big(\gamma(x(s_{i,k}),x_i(s_{i,k}) ) \big)\Big) }{\pi}.
 	\end{equation}
 \end{definition} 

Both $FUNTA$ and $rFUNTA$ can detect certain shape outliers, particularly those affected by local noise or irregular oscillations. However, they are insensitive to magnitude or location outliers because the centering step removes positional information. Moreover, since these measures rely solely on tangent intersection angles, they fail to capture certain types of shape deviations. \red{In particular, tangent-angle summaries may not distinguish all types of global shape departure.} Finally, the depth values and induced rankings are not invariant to curve scaling, so their sensitivity to shape depends on the measurement units of the functional data.

\bibliographystyle{IEEEtranDOI}
\bibliography{bibliography}